\documentclass[aps,prl,twocolumn, 10pt,
showkeys,superscriptaddress,nofootinbib,longbibliography]{revtex4-2}

\usepackage{graphicx}      
\usepackage{dashrule}

\usepackage{amsfonts,amssymb,amsmath,mathrsfs,appendix}
\usepackage{import}
\usepackage{transparent}
\usepackage{siunitx}
\usepackage{listings}
\usepackage{xcolor}
\usepackage{dashrule}
\usepackage{xr-hyper} % referencing the supplement

\usepackage{hyperref}% add hypertext capabilities
\hypersetup{
    colorlinks,
    linkcolor={red!50!black},
    citecolor={blue!50!black},
    urlcolor={blue!80!black}
}
\usepackage{pdfpages} % include pdfs
\usepackage{pgffor} % for loops

\makeatletter

\AtBeginDocument{\let\LS@rot\@undefined}
\makeatother
\newif\ifarXiv
\arXivtrue 
\newcommand{\ket}[1]{| #1\rangle}
\newcommand{\bra}[1]{\langle #1|}

\newcommand{\kl}{k_L}

\newcommand{\bxi}{\boldsymbol{\xi}}

\newcommand{\Gsf}{\textsf{G}}
\newcommand{\Asf}{\textsf{A}}

\newcommand{\br}{{\boldsymbol{r}}}
\newcommand{\bb}{{\boldsymbol{b}}}

\newcommand{\bR}[1]{\boldsymbol{R}^{(#1)}}

\newcommand{\av}[1]{\langle #1 \rangle}

\newcommand{{\bcE}}{\boldsymbol{\mathcal{E}}}
\newcommand{{\cE}}{\mathcal{E}}

\newcommand{\orcid}[1]{\href{https://orcid.org/#1}
	{\includegraphics[width=7pt,height=7pt]{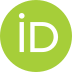}}}

\begin{document}

\title{Fine Structures in Bragg Scattering
%\\
%Goos-Hänchen caused aberrations in matter-wave Bragg-beam splitters\\
%Coherent fragmentation led anomalous motions in Bragg beam-splitter\\
%Paradoxical entangled motion in Bragg-scattering\\
%Paradoxical movements of Bragg-scattering fragments\\
%Paradoxical movements of Bragg-scattering fragments due to entangelement\\
%Paradoxical movements of Bragg-scattered diffraction wavelets\\
%Coherent fragmentation causes paradoxical movements in Bragg-scattering\\
%Paradoxical movements due to coherent fragmentations in Bragg-scattering\\
%Coherent fragmentation of diffraction wavelets in Bragg-scattering
}
%\title{Goos-Hänchen effect in matter wave Bragg beam splitters}
% \author{Your Name}
% \affiliation{Your Institute}

\author{Abhay Mishra\,\orcid{0000-0002-9783-8728}}
\email{Abhay.Mishra@tu-darmstadt.de}
% \affiliation{Fraunhofer Institute for Technological Trend Analysis INT, Appelsgarten 2, 53879 Euskirchen, Germany}
\author{Adam Abdalla\,\orcid{0000-0002-5823-8789}}
\author{Oleksandr V. Marchukov\,\orcid{0000-0003-0331-0322}}
%\affiliation{A}
\affiliation{Institut für Angewandte Physik, Technische Universität Darmstadt, 64289 Darmstadt, Germany}
% \affiliation{Institute f\"{u}r Photonik, Leibniz Universit\"{a}t Hannover, Nienburger 17, 30167 Hannover}
\author{Simon Kanthak\,\orcid{0000-0002-6576-8753}}
\affiliation{Institut für Physik, Humboldt-Universität zu Berlin, 12489 Berlin, Germany}
\author{Markus Krutzik\,\orcid{0000-0001-9591-9252}}
\affiliation{Institut für Physik, Humboldt-Universität zu Berlin, 12489 Berlin, Germany}
\affiliation{Ferdinand-Braun-Institut (FBH), Gustav-Kirchhoff-Str. 4, 12489 Berlin, Germany}
\author{Sven Abend\,\orcid{0000-0001-9539-3780}}
\author{Ernst M. Rasel\,\orcid{0000-0001-7861-8829}}
\affiliation{Leibniz Universität Hannover, Institut für Quantenoptik, Welfengarten 1, D-30167 Hannover, Germany}
\author{Reinhold Walser\,\orcid{0000-0003-4937-1008}}
\affiliation{Institut für Angewandte Physik, Technische Universität Darmstadt, 64289 Darmstadt, Germany}

%\date{\today}

\begin{abstract}
Fine structures emerge in Bragg scattering of matter-waves 
by entangling  the longitudinal- and transversal motion in laser beams.
Flashing-on two interfering laser beams creates a light-grating for ultracold matter-waves.  The light-grating forms an optical potential, which factorizes into a longitudinal standing-wave times a transversal envelope. 
This potential is not-separable. After the Bragg-pulse, the two dominant longitudinal diffraction orders $\pm k$ are entangled with the transversal motion, featuring a four-fold splitting of the wave-packets.
This causes  anomalous tilts, shifts and distortions in the outgoing diffraction wavelets, akin to the optical Goos-H\"anchen effect. 
%Our analytical approximations of the coupled dynamics are in agreement with full numerical (3+1)-D Gross–Pitaevskii simulations. 
Repetitions of $M$ Bragg-pulses lead to a geometric progression  
of this splitting $\sim 4^M$ and will affect long-time and large-momentum-transfer interferometry.

\end{abstract}

\keywords{Atom interferometry, Bose-Einstein condensate, Bragg-scattering, Bragg-beam splitter, Goos-H\"anchen effect}

\maketitle
%\textit{Introduction--}
Exactly a century ago, in 1926, Erwin Schrödinger fomulated the principles of  undulatory mechanics for obtaining spectra, shapes and the dynamics of matter-waves \cite{schoedingerI1926,schroedingerII1926,SchrodingerIII1926,schroedingerIV1926}. Then, 
he  introduced coherent states \cite{schroedingerV1926}  
connecting microsopopic to macroscopic quantum physics.
In the era of the incompleteness discussion of 1935 \cite{Einstein1935,Bohr1935,Schrodinger1935}, he deemed  entanglement as the key trait of quantum mechanics proposing the proverbial "cat state experiment" \cite{Schoedinger35situationI}. 
%The superposition principle causes interference and multipartite-entanglement. % In a fifth publication \cite{schroedingerV1926}, he described the continuous transition from microsopopic to the macroscopic mechanics with coherent states. 
%Atomiand make useutilize beam--splitters are integral devices for matter-wave interferometers.
%Earlier works related to this work.........\\
%Probing the spatial distribution of $k$-vectors in situ with BECs \cite{Gaudout2025}\\
%Goos-Hänchen and Imbert-Fedorov shifts \cite{Goos1947,Newton1952, Ignatovich2004,Huang2008,Aiello2008,Merano2009,Aiello2009,Haan2010,Löffler2012,Yallapragada2016,Haan2025,Thien2025}
%atomic Borrmann effect \cite{Borde1999,Antoine2006}
%observation in optical lattice clocks \cite{Blatt2009,Ludlow2015}
Later generations forged quantum principles into technological devices to create and utilize macroscopic waves, for example for massive bosons \cite{NP2001}, fermions \cite{NP2025},
or entangled photons \cite{NobelCommittee2022}.
\newline
%Happy birthday, Schrödinger-equation!

Today, atom interferometry (AI)  with  Bose-Einstein condensates (BEC) \cite{Becker2018,Bongs2019,Lachmann2021,Elliott2023,Buchmueller2023,dobkowski2026} using atom-chips 
\cite{Ott2001,Folman2002,folman16,Reichel2011} is such quantum technology \cite{Ye2024,YagoMalo2024}.
For example, it is used to test the equivalence 
principle \cite{Aguilera2014a,Roura2017,Asenbaum2020}, quantum gravity \cite{Ball2026,Margalit2021}, inertial \cite{Canuel2006,Stolzenberg2025} and rotational sensing \cite{Marti2015,Gersemann2020}, as well as 
atomic gravimetry \cite{Hardman2016,Cassens2025} for geo-exploration. 
Analogous to optical Mach-Zehnder interferometry (MZI), the sensitivity of AI is proportional to the momentum separation between the two interferometric arms. 
Large momentum transfer (LMT) \cite{Dubetsky2023, Kirsten-Siem2023,Muller2009,Mller2008} is way  to enhance sensitivity. 
But in LMT techniques, whether by Bloch oscillation \cite{Clad2009,Gebbe2021} or sequential Bragg diffraction \cite{Dubetsky2023,Bguin2023,Rodzinka2024}, 
spatio-temporal laser intensity-, phase- and polarization variations put 
technical limits on precision \cite{Neumann2021}.
%, and this puts stringent constraints on pulse shaping.
\begin{figure}[t]
    \centering
	 \def\svgwidth{0.90\columnwidth}
     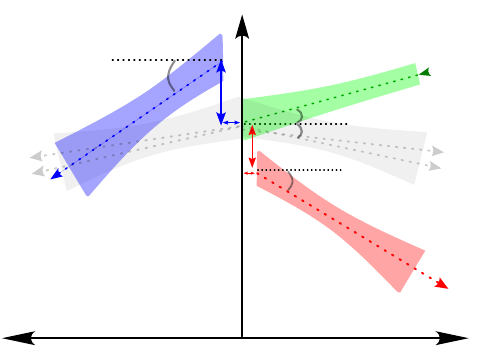   
    \caption{A BBS formed by counter-propagating Gaussian laser beams with minimum waist $w_0$. Only the positive side $0<y<w_0$ 
    between the beam axis $x$ and the waist $w(x)$ (gray curve) is shown. 
    The incoming matter-wave packet (green) is decentered from the laser-beam axis, when the laser-beams are turned on. After the short pulse 
    $\tau_{\text{b}}$, an out-going transmitted $\psi^{(0)}(\br,t)$ (blue) and a reflected wavepacket 
    $\psi^{(1)}(\br,t)$ (red) emerge. 
    Ray optics predicts a four-fold fragmentation of reflected and transmitted rays (gray dotted). Wave-optics generates two transmitted 
    $(\psi^{(0)}_1(\br,t)$, $\psi^{(0)}_3(\br,t))$ and reflected
    $(\psi^{(1)}_1(\br,t)$, $\psi^{(1)}_3(\br,t))$ wave-fragments (cf. Fig.~\ref{fig:optical_dipole_potentials}).
    Due to interference, the out-going wave-packets 
    $\psi^{(0)}(\br,t)$ (\textcolor{blue}{$\updownarrow$}, blue) and 
    $\psi^{(1)}(\br,t)$ (\textcolor{red}{$\updownarrow$}, red) are shifted from the point of incidence and tilted by an angle  $\theta_0\neq\theta_1 \neq \theta$.
    \label{fig:schematic}}
\end{figure}

A Bragg-beam splitter (BBS) \cite{Kazantsev198575,Kozuma1999,Cronin2009}, 
formed by Gaussian laser beams is an integral AI component and depicted in Fig.~\ref{fig:schematic}. Ideally, BECs are created identically in shape, particle number, and are placed perfectly in the center of beam waist. In reality, there is a scatter of particle numbers and positions are decentered, in general. 
Ideally, a BBS diffracts a BEC in two well defined momentum fragments \cite{Cronin2009,Szigeti2012}. 
In reality, even for ideal momentum-states higher order diffraction 
occurs \cite{Jenewein2022,Bguin2023,Martnez-Lahuerta2026}. 
For three-dimensional wave-packets 
the complexity is enhanced by dispersive wave-phenomena, 
like the Goos-H\"anchen effect for light \cite{Newton1952,Goos1947,GrossGoosHaehnchen2005,Loeffler2012} 
%the Imbert-Fedorov effect \cite{Aiello2009,Huang2008,Ignatovich2004} 
%and have been observed in recent 
and neutrons \cite{Haan2010,Haan2025,Thien2025},
or the absorptive Borrmann effect for neutrons \cite{borrmann1941extinktionsdiagramme,borrmann1950absorption,Zeilinger1980}
and neutral atoms \cite{Oberthaler1996,Batelaan1997,Borde1999, Antoine2006,Cronin2009}. 
In the absorptive Borrmann effect, destructive interference cancels the absorption at the crystal lattice planes and enhances the transmission anomalously. 
Both effects lead to lateral shifts and angular tilts beyond the Newtonian reflection law \cite{Newton1952}, as well as modifications of the phase- and transmission coefficient.

Optical lattice clocks are also afflicted by similar effects. To achieve the ultimate time uncertainties \cite{Ye2024}, one needs to consider the clock frequency shift due to inhomogeneous variations of the lattice potential, which couples the longitudinal- and transversal motion \cite{Blatt2009,Ludlow2015}. 
 
%In classical wave optics with 2D or higher dimensional mediums, light beams are known to get extra shifts and tilts due to finite size of laser and reflection at the interface of different mediums, this phenomena is known as Goos-H\"anchen effect \cite{Newton1952,Goos1947,Merano2009,Löffler2012}. A similar effect is Imbert-Fedorov shift \cite{Aiello2009}. Recently, efforts have been put to show these effects theoretically \cite{Huang2008,Ignatovich2004} and in  matter wave scattering experiments \cite{Haan2010,Haan2025,Thien2025} imparting extra shifts and tilts to matter wave beam .% 

% Another effect which is similar, and discussed in the cont  ext of waves diffracting in absorbing crystals is the Borrmann effect\cite{Bormann, rasel}. 
% Here the diffracted wavepacket is shifted along a non-attenuating trajectory orthogonal to crystal surface. It has also been suggested as an analogous phenomenon by many authors in the context of atom and laser interaction induced shifts of diffraction wavepackets \cite{Borde1999,Antoine2006}.  

Currently, AI is at the accuracy levels of 
$10^{-9}-10^{-12}$  for acceleration, gravity, rotation and the fine-structure constant measurements \cite{Dutta2016,Zhan2020,Morel2020,Asenbaum2020}. 
Further improvements are required to explore ultralight dark matter and energy as well as the weak equivalence principle with dual species with AI on Earth
\cite{Canuel2018,Graham2013,Abe2021,Abend2024,Abdalla2025,Arduini2026} and  in space  
\cite{Muntinga2013a,Becker2018,Frye2021,Williams2024,Elliott2023,Struckmann2024}. For these high precision measurements and instrumentation in non-lab environments, it is essential to rectify any matter-wave-optical  aberrations \cite{Teske2023,Teske2023b}. 
%in a general 3D setup of the BBS with possible experimental errors in wavepacket position.

% ++++++++++++++++++++++++
% In this Letter, we describe the three-dimension wave-optical 

% using the full 3D model of BBS, with motion in both transverse and longitudinal directions being considered, 

% we report the shifts and tilts of wavepackets in BBS. 

% % As we do a free space AI, and we also don't have any absorbing crystal present, we consider that the shifts and tilts are not attributed to Borrmann effect. 

% By using a suitable two mode diffraction model, we observe the further fragmentation of our diffraction wavelets. 

% Each diffraction wavelet being in the superposition of various momentum states leads to slowing down of effective Rabi frequency, leading to an inefficient population transfer. 

% It also causes the deformation in the diffraction wavelets. 

% Using this model, we have obtained a closed form expression, showing 
% the shifts and tilts of the wavelets.        

% +++++++++++++++++++++++++++

%%%%%%%%%%%%%%%%%%%%%%%%%%%%%%%%%%%%%%%%%%%%%%%%%%%%%%%%%
In this Letter, we consider the BBS of Fig.~\ref{fig:schematic}, 
arising from the 
interference of two counter-propagating bi-chromatic Gaussian laser-beams along the $x-$axis in the lab-frame. 
In a particular co-moving inertial frame \cite{Neumann2021}, atoms see a common laser frequency $\omega_L$  with opposing wavevectors $\pm k_L \boldsymbol{e}_x$.
Then, the positive frequency electric 
field amplitude 
$\boldsymbol{E}^{(+)}(\br,t)=\boldsymbol{\epsilon} e^{-i \omega_L t}\cE(\br,t)$ 
reads
\begin{align}
    \cE(\br,t)&=\cE_{R}(\br,t) e^{i k_L x}+\cE_{L}(\br,t) e^{-i k_L x}.
\end{align}
 Both left and right ($L/R$) going laser fields have the same polarization $\boldsymbol{\epsilon}$.
In order to avoid spontaneous emission, the lasers are far detuned $\Delta = \omega_L - \omega_{eg}$ with
$|\Delta|  \gg  \gamma $ (natural linewidth) from the atomic transition frequency $\omega_{eg}$. 
For simplicity, we assume for the field amplitudes
  $\cE_{L}(\br,t)=\cE^{*}_{R}(\br,t)$. From 
  the ac-Stark-shift, one obtains the optical dipole potential in the internal atomic ground state 
  $V(\br,t)=|\boldsymbol{d}_{eg} \cdot \boldsymbol{\epsilon}\,  \cE(\br,t)|^2/(4 \Delta \hbar)$. For 
  red-detuning $\Delta<0$, the potential is attractive
\begin{gather}
\label{eq:opticaldipolepotential}
    {V(\br,t)=-2 \hbar\,\Omega(\boldsymbol{r},t)
\cos^2{(\kl x-\theta(\boldsymbol{r}))} < 0.}
\end{gather}
%&=2 V_0|\frac{x_\mathcal{R}}{i q(x)} e^{ - \frac{\rho^2 k_L}{2i q(x)}}|^2 \cos^2{(k_{L}x-\theta)}
Here, we introduce the two-photon Rabi frequency as
\begin{align}
\label{eq:twophotonrabi}
 \Omega(\boldsymbol{r},t)&=\Omega_0(t) |v(x,\rho)|^2,&
    v(x,\rho)&=\frac{x_\mathcal{R}}{i q(x)} e^{ - \frac{\rho^2 k_L}{2i q(x)}}.
\end{align}
with a temporal amplitude $\Omega_0(t)$ and a spatial beam shape $v(x,\rho)$, which follows from the paraxial "optical Schrödinger" equation \cite{Monika1997}.
$\theta(\boldsymbol{r})$ is the relative beam-phase,  the cylindrical radius is $\rho=\sqrt{y^2+z^2}$, 
$q(x)=x-ix_\mathcal{R}$ denotes the complex beam parameter,  $x_\mathcal{R}= \kl w_0^2/2$ is the Rayleigh range and the beam waist is $w_0$. 
Close to the beam-waist $|x| \ll x_\mathcal{R}$, it simplifies to 
\begin{align}
    \label{eq:V2photon}
    V(\br,t) \approx -2 \hbar\,\Omega(\rho,t)\cos^2{(k x-\theta)},
\end{align}
where, 
$\Omega(\rho,t)=\Omega_0(t) 
\exp{[-2\rho^2/w_0^2]}$. 
The wavevector $k=\kl-x^{-1}_\mathcal{R}$ 
is corrected by the Guoy-phase gradient. 

%\textit{Bragg beam-splitter for Bose-Einstein condensates}
A $N$-particle  Bose-Einstein condensate
  evolves in the 
Gross-Pitaevskii mean-field equation (GPE) 
\begin{align} 
\label{eq:gpe}
    i \hbar \partial_t \psi(\br,t)& =[
    \hat{H}_0+
     g |\psi|^2 ]\psi, 
%     &\int \text{d}^3 r |\psi|^2=N.
\end{align}
% where we split the kinetic energy into a longitudinal ($x$) and transversal ($\perp$) part. 
with a Hamiltonian
$\hat{H}_0=\hat{p}_x^2/2m + \hat{\boldsymbol{p}}_\perp^2/2  + V$ and an atomic mass $m$.
Binary interactions, characterized by a constant $g$, will be disregarded here, as the mean-field energy is very weak in long time scale AI experiments \cite{Muntinga2013a} and 
the discussed effect is a single-particle phenomenon. 

% We use the size of the condensate $l_0$ and its localization energy  
% $\hbar\omega_0=\hbar^2/m l_0^2,$ as length and energy scales.

After a Bragg-pulse, two diffraction orders emerge 
\begin{align}
\label{eq:braggansatz}
\psi(\br,t)&=
e^{-i \delta t/2 }\psi^{(0)}(\br,t)+e^{i \delta t/2 }
\psi^{(1)}(\br,t)+\ldots
\end{align}
predominantly. We factorize  the  diffraction order waves
$\psi^{(i)}(\br,t)=u^{(i)}(x,t)\chi^{(i)}(y,z,t)$
in longitudinal wavelets $u^{(i)}(x,t)$ moving  into opposite directions with  wavenumbers $K_x^{(0/1)}=\mp k+\kappa$ and transverse modes $\chi^{(i)}(y,z,t)$. A small residual velocity $v=\hbar\kappa/m$ of the initial matter-wave  can be considered, for generality. 
It leads to a Doppler detuning $\delta=2 k v$ between the wavepackets. 
In the spirit of the Born-Oppenheimer approximation \cite{Born1927A,Smith1969}, we  assume a free ballistic evolution of the longitudinal wavelets as normalized Gaussians 
\begin{gather}
\label{eq:Gaussian0form}
    u^{(i)}(x,t)=e^{-\Theta(x-X^{(i)}(t),t)}/\sqrt{\sigma_x},\\
    \Theta(\xi,t)=\tfrac{\Gsf_x(t)}{4}\xi^2
    -iK^{(i)}_x\xi
    -i\tfrac{\hbar(K^{(i)}_x)^2}{2m} t -
    \tfrac{\ln{( \Gsf^{2}_x(t)\sigma^{4}_x/2\pi)}}{4},\notag
\end{gather}
with a center-of-mass $X^{(i)}(t)=\hbar K^{(i)}_x t/m$ 
%+\ln{(\tfrac{\Gsf_x(t)}{\Gsf_{0x}})^{\tfrac{1}{2}}(\tfrac{2\pi}{\Re[\Gsf_{0x}]})^{\tfrac{1}{4}}}
, a complex beam parameter 
$\Gsf^{-1}_x(t)=\sigma^2_{x}(1+i t/t_H) $ with 
the Heisenberg time $t_H=2m \sigma_x^2/\hbar$.
If the initial width of the longitudinal wavelet 
$\sigma_{x}$ covers many optical wavelength
$k\sigma_x\gg1$, then the longitudinal states
are quasi-orthogonal 
$\langle u^{(n)},u^{(m)}\rangle=\delta^{nm}$.

Inserting the  Bragg-ansatz \eqref{eq:braggansatz} into  \eqref{eq:gpe} 
leads to
\begin{gather}
\begin{aligned}
\label{eq:TDSEspinor}
i\hbar\partial_t
\boldsymbol{\chi}(\br,t)
&=\mathsf{H}(t)
\boldsymbol{\chi},
&
\mathsf{H}(t)&=\frac{\hat{\boldsymbol{p}}_\perp^2}{2m} -\frac{\delta}{2} \hat{\sigma}_z + \mathsf{V}(t),
\end{aligned}\\
\begin{aligned}
\mathsf{V}(\rho,t)=
-\hbar\,\Omega(\rho,t)
\begin{pmatrix}
1& \frac{e^{2i\theta-\gamma (t)}}{2}\\
\frac{e^{-2i\theta-\gamma (t)}}{2} & 1
\end{pmatrix},
\label{eq:optical_potentialBraggbasis}
\end{aligned}
%\zeta(t)=\frac{e^{2i\theta-\gamma (t)}}{2}\\
%&=-\hbar\,\Omega(\rho,t)-\boldsymbol{\mu}.\boldsymbol{B}
\end{gather}
for the transversal spinor-field
\begin{math}
\boldsymbol{\chi}=
(\chi^{(0)}, \chi^{(1)} )^\top.
\end{math}
The single photon recoil velocity $v_r=\hbar k/m$ sets the time $T_s=\sigma_x/v_r$ for the 
spatial separation of the initially coinciding counter-propagating wave-packets
 \eqref{eq:Gaussian0form}. Similarly, single photon recoil frequency reads $\omega_r=\hbar k^2/2m$.
For short Bragg-pulses $t\ll T_s$, an attenuation factor $\gamma(t)$ can be disregarded. 

By diagonalizing the potential matrix \eqref{eq:optical_potentialBraggbasis}
\begin{align}
\label{eq:adiabaticpotential}
\mathsf{V}(\rho,t)\,
\boldsymbol{w}_{j}&=v_{j}(\rho,t)\,\boldsymbol{w}_{j},
&
j&=\{1,3 \},
\end{align}
one finds eigenvectors $[\boldsymbol{w}_1,\boldsymbol{w}_3]$, which are independent of $(\boldsymbol{r},t)$. The two eigenpotentials $v_{j}(\rho,t)=-j\hbar\,\Omega(\rho,t)/2$ are the cause of the emergence of 
\emph{fine structures}.
The physics becomes particularly simple for resonant Bragg-scattering with $\delta=0$. Then, the two subspaces-modes  
%%%%%%%%%%%%%%%%%%%%%%%%%%%%%%%%%%%%%%%%%%%%%%%%%%%%%%%%%%%%%%%%%%%%%%%%%%%Dressed‑state propagators:
%In the original frame the exact time evolution reads
% \begin{align}
% \ket{\Phi{(t)}}&=e^{-i\hat{\mathsf{H}}'t/\hbar}\ket{\Phi(0)},
% \end{align}
%%%%%%%%%%%%%%%%%%%%%%%%%%%%%%%%%%%%%%%%%%%%%%%%%%%%%%%%%%%%%%%%%%%%%%%%%%%%
%\begin{align}
%\boldsymbol{\chi}{(t)}&=\mathsf{W}
%\mathsf{U}'(t)
%\mathsf{W}^\dagger
%\boldsymbol{\chi}(0),
%&
% \mathsf{U}'(t)&=
% \mathcal{T}
%e^{-i 
%\int_{0}^t 
%\text{d}\tau
%\mathsf{H}'(\tau)/\hbar}
%\end{align}
\begin{align}
	\chi_j^{(i)}(t)&=
	U_j(t)
	\chi^{(i)}(0),
	&
	U_j(t)&=\mathcal{T}
	e^{-i 
		\int_{0}^t 
		\text{d}\tau
		H'_{j}(\tau)/\hbar
	},
\end{align}
evolve independently
with 
\begin{math}
	H'_{j}(t)= \hat{\boldsymbol{p}}_\perp ^{2}/2m+v_{j}(\rho,t).
\end{math}
The initial input fields of the Bragg-pulse
are $\chi^{(i)}(y,z,0)$ with $i\in\{0,1\}$.
For the transversal motion, no adiabatic approximation \cite{marksteiner1995localization} was involved.
%
%After performing the dressed state transformation with the eigenvectors matrix of $\mathsf{V}(y,z,t)$,
%% {
%% \begin{align}
%% W=\bigl[\boldsymbol{w}_{1},\boldsymbol{w}_{3}\bigr]
%% =\frac{1}{\sqrt2}
%% \begin{pmatrix}
%% 1 & 1\\
%% -\,e^{-2i\theta} & \;e^{-2i\theta}
%% \end{pmatrix},
%% \end{align}}
%
%Alongwith the assumptions of $ \delta=0 $, and after back-rotation into original basis of transverse spinor, we obtain a general solution for the zeroth ($u^{(0)}$) and first ($u^{(1)}$) diffraction order wavepackets in the transverse direction as given by ,
The back-transformation to the original basis acts like 
transversal MZ interferometer with path dependent propagators 
$U_{1}(t), U_{3}(t)$,
\emph{splitting} a single input into four fragments
\begin{align}
\label{eq:wavelet01}
\chi^{(0, 1)}(t)&=\tfrac{
\chi^{(0, 1)}_{1}(t) +\chi^{(0, 1)}_{3}(t)
}{2}
+
\tfrac{
\chi^{(1, 0)}_{3}(t)-\chi^{(1, 0)}_{1}(t) 
}{2 e^{\mp 2i\theta}}.
\end{align}
% \begin{align}
% \label{eq:wavelet1}
% \chi^{(1)}(t)&=\frac{
% \chi^{(1)}_{1}(t) +\chi^{(1)}_{3}(t)
% }{2}
% -
% \frac{
% \chi^{(0)}_{1}(t) -\chi^{(0)}_{3}(t)}{2 e^{2i\theta}}.
% \end{align}
%where $\chi^{(i)}_{j}(t)$ corresponds to evolution of spinor components,  under the two eigenpotentials, $v_{1}(y,z,t)=
%\hbar \Omega(y,z,t)/2$ and $v_{3}(y,z,t)=3\hbar \Omega(y,z,t)/2$ of Eq. \eqref{eq:optical_potentialBraggbasis} for $j\in\{1,3\}$ respectively. 

In Fig.~\ref{fig:schematic}, we consider a 
void input $\chi^{(1)}(y,z,0)=0$ for the BBS. 
Thus, the 3D diffraction orders waves read
\begin{align}
\label{eq:wavelet00}
\psi^{(0)}(t)&=
\left(
\psi^{(0)}_{1}(t) +\psi^{(0)}_{3}(t)
\right)/2,\\
\label{eq:wavelet11}
\psi^{(1)}(t)&=
\left(
\psi^{(1)}_{3}(t) -\psi^{(1)}_{1}(t)
\right)/(2e^{2i\theta}).
\end{align}
%%%%%%%%%%%%%%%%%%%%%%%%%%%%%%%%%%%%%%% COM
where, $\psi^{(i)}_{j}(t) = u^{(i)}(t)\chi^{(0)}_{j}(t)$. The diffraction orders $\psi^{(i)}$ are orthogonal subensembles.  For long times $t>T_s$, this is quite obvious, 
when the two outgoing-beams are spatially well resolved. 
However, it is also true during and shortly after the beam-splitter pulse when viewed from $k$-space. 
One can evaluate the center-of-mass (COM) positions $\av{\hat{\boldsymbol{R}}(t)}^{(i)}=(X^{(i)}(t),Y^{(i)}(t),Z^{(i)}(t))$
and wave-vectors $\av{\hat{\boldsymbol{K}}(t)}^{(i)}=(K_x^{(i)}(t),K_y^{(i)}(t),K_z^{(i)}(t))$
for the subensembles 
\begin{align}
    \av{\hat{\boldsymbol{R}}(t)}^{(i)}&=
    \langle\psi^{(i)}(t), \boldsymbol{R}\psi^{(i)}(t)\rangle/n^{(i)}(t),\label{eq:formexpRi}\\
        \av{\hat{\boldsymbol{K}}(t)}^{(i)}&=
    \langle\psi^{(i)}(t), -i \nabla \psi^{(i)}(t)\rangle/n^{(i)}(t),\label{eq:formexpKi}
\end{align}
with the occupation numbers $ n^{(i)}(t)=\|\psi^{(i)}(t)\|^2$.

\begin{figure}[htbp]
    \centering
	 \def\svgwidth{\columnwidth}
     %% Creator: Inkscape 1.4.2 (ebf0e940d0, 2025-05-08), www.inkscape.org
%% Accompanies image file 'pos_mom_xy_pm_with_analytical_latest_3.pdf' (pdf, eps, ps)
\begingroup%
  \makeatletter%
  \providecommand\color[2][]{%
    \errmessage{(Inkscape) Color is used for the text in Inkscape, but the package 'color.sty' is not loaded}%
    \renewcommand\color[2][]{}%
  }%
  \providecommand\transparent[1]{%
    \errmessage{(Inkscape) Transparency is used (non-zero) for the text in Inkscape, but the package 'transparent.sty' is not loaded}%
    \renewcommand\transparent[1]{}%
  }%
  \providecommand\rotatebox[2]{#2}%
  \newcommand*\fsize{\dimexpr\f@size pt\relax}%
  \newcommand*\lineheight[1]{\fontsize{\fsize}{#1\fsize}\selectfont}%
  \ifx\svgwidth\undefined%
    \setlength{\unitlength}{244.80000687bp}%
    \ifx\svgscale\undefined%
      \relax%
    \else%
      \setlength{\unitlength}{\unitlength * \real{\svgscale}}%
    \fi%
  \else%
    \setlength{\unitlength}{\svgwidth}%
  \fi%
  \global\let\svgwidth\undefined%
  \global\let\svgscale\undefined%
  \makeatother%
  \begin{picture}(1,0.78235294)%
    \lineheight{1}%
    \setlength\tabcolsep{0pt}%
    \put(0,0){\includegraphics[width=\unitlength,page=1]{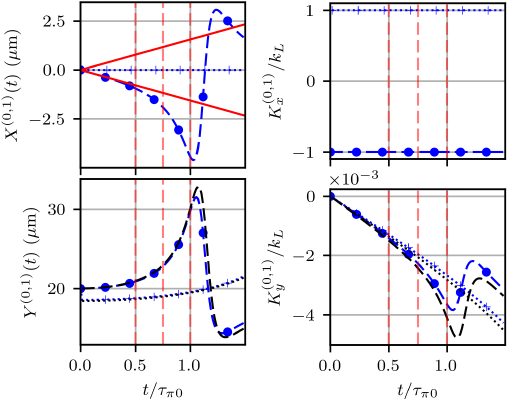}}%
    \put(0.17099362,0.29747426){\color[rgb]{0,0,0}\makebox(0,0)[lt]{\lineheight{1.25}\smash{\begin{tabular}[t]{l}$(c)$\end{tabular}}}}%
    \put(0.66043691,0.30136651){\color[rgb]{0,0,0}\makebox(0,0)[lt]{\lineheight{1.25}\smash{\begin{tabular}[t]{l}$(d)$\end{tabular}}}}%
    \put(0.66530217,0.69545109){\color[rgb]{0,0,0}\makebox(0,0)[lt]{\lineheight{1.25}\smash{\begin{tabular}[t]{l}$(b)$\end{tabular}}}}%
    \put(0.17417759,0.69144048){\color[rgb]{0,0,0}\makebox(0,0)[lt]{\lineheight{1.25}\smash{\begin{tabular}[t]{l}$(a)$\end{tabular}}}}%
  \end{picture}%
\endgroup%
    
    \caption{COM coordinate $(X^{(0, 1)}(t),Y^{(0,1)}(t))$ and $(K^{(0,1)}_x(t),K^{(0,1)}_y(t))$  vs. time $t/\tau_{\pi0}$, during a 
    Bragg-pulse with strength
    $\Omega_0=0.5 \omega_r$ 
    and duration 
    $\tau_{\text{b}}=1.5\, \tau_{\pi0}$.
Initially, a decentered separable Gaussian wave-packet is at  $(\num{0},\num{20},\num{0})$ \si{\micro\meter} with
$K^{(0)}_x(0)=-k_L$ and $K^{(0)}_{y,z}(0)=0$:
    (a,b) longitudinal direction, 
    (c,d) transversal direction. 
    Symbols: (numerical) zeroth order with superscript $'0'$(\textcolor{blue}{$\bullet$}\textcolor{blue}{- -}), first order with superscript $'1'$(\textcolor{blue}{$+$}\textcolor{blue}{...}), (analytical) \textcolor{black}{\hdashrule[0.3ex]{2em}{1.0pt}{2pt}}, \textcolor{black}{\hdashrule[0.3ex]{1em}{1.5pt}{0.8pt}} respectively, and free evolution trajectory, $\pm k_L t$ (\textcolor{red}{\rule[0.5ex]{1.0em}{1.5pt}}). The shift $Y^{(0)}(t)$ is of the order  of the widths of the wavepacket $\sigma_{x,y,z}$=$\SI{10}{\micro\meter}$.
     }
    \label{fig:expectation_value_bragg}
\end{figure}

The four diffraction fragments $\psi^{(i)}_{j}(t)$ in  
\eqref{eq:wavelet00}, \eqref{eq:wavelet11}  move along the classical trajectories according to Ehrenfest-theorem
in Fig.~\ref{fig:schematic}: 
free-evolution in 
$x$-direction (a small back-action can be noticed in the numerical studies of
Fig.~\ref{fig:expectation_value_bragg},
but is neglected within the Born-Oppenheimer approximation 
\eqref{eq:Gaussian0form}) and an accelerated motion in the transversal potentials $v_j(\rho,t)$. 
However, the motion of the out-beams $\psi^{(i)}(t)$  is afflicted by the interference of the fragments $\psi^{(i)}_{j}(t)$. 
% This leads to the  shifts $X^{(i)}(t),Y^{(i)}(t)$ and tilts 
% $K_x^{(i)}(t),K_y^{(i)}(t)$ of the subensembles displayed in Fig.~\ref{fig:expectation_value_bragg}.

In the \emph{impact approximation}, the kinetic energy  \eqref{eq:TDSEspinor} is neglected, and we obtain simple expressions for COM positions and momenta of the diffracted beams, \eqref{eq:formexpRi}, \eqref{eq:formexpKi}. Moreover, we consider a step-pulse with duration $\tau$ and  a void right traveling input field   $\chi^{(1)}(y,z,0)=0$ \eqref{eq:braggansatz}. Then, the position-dependent Bragg-fragments   
\begin{align}
    % \chi^{(0)}(\tau)_{I}&=
    % e^{-i\Omega\tau}
    % [\cos{(\widetilde{\Omega}(\rho)t/2)}C{(\tau)}+\frac{i\delta}{\widetilde{\Omega}}S(\tau)]\chi^{(0)}(0),
    % \chi^{(0)}(\tau)_{I}&=
    % e^{-i\Omega\tau}
    % \left[\cos{\tfrac{\widetilde{\Omega}(\rho)t}{2}}+\frac{i\delta}{\widetilde{\Omega}}
    % \sin{\tfrac{\widetilde{\Omega}(\rho)t}{2}}\right]\chi^{(0)}(0),\\
    % \chi^{(0)}(\tau)_{I}&=
    % e^{i\Omega\tau}
    % \left(
    % \cos{\frac{\widetilde{\Omega}\tau}{2}}
    % +
    % \frac{
    % i\delta}{\widetilde{\Omega}}
    % \sin{\frac{\widetilde{\Omega}\tau}{2}}
    % \right)
    % \chi^{(0)}(0),\\
    % \chi^{(1)}(\tau)_{I}&=
    % e^{i\Omega\tau+2i\theta}
    % \frac{i \Omega}{\widetilde{\Omega}}\sin{\frac{\widetilde{\Omega}\tau}{2}}\chi^{(0)}(0),
    \chi^{(0)}(\tau)_{I}&=
    e^{i\Omega\tau}
    \cos{(\Omega\tau/2)}
    \chi^{(0)}(0),\\
    \chi^{(1)}(\tau)_{I}&=
    i e^{i\Omega\tau+2i\theta}
    \sin{(\Omega\tau/2)}\chi^{(0)}(0),
\end{align}
oscillate at a position dependent Rabi-frequency
$\Omega(\rho)$.  
Assuming a narrow  transverse input-wave $\chi^{(0)}(y_0,z_0,0)$ with a width $\sigma_y\ll w_0$, the Bragg-populations oscillate
\begin{align}
	n^{(0)}(t)=\|\psi^{(0)}(t) \|^2\approx 
    N
	\cos^2{
		\left(\Omega(\rho_0)t/2\right)}.
\end{align}
By linearizing $\Omega(\rho)$  \cite{SM}
around $(y_0, z_0=0)$ with $\rho_0=|y_0|$,  the COM position and momenta  read,
% \begin{gather}
%    Y^{(0, 1)}(t) = \frac{1\pm e^{-\Gamma^2 t^2} 
%    \cos{[(\Omega_e-\Omega_s) t]}}
%    {1\pm e^{-\Gamma^2 t^2}\cos{(\Omega_e t)}}y_0,   \label{eq:formulaBraggcomponents01y}\\ 
%    \begin{aligned}
%    \hbar K_y^{(0, 1)}(t)&= F_0 t,&
%    F_0&=-4 y_0\hbar \Omega(\rho_0)/w^2_0.
%    \label{eq:formulaBraggcomponents01K}
%    \end{aligned}
% \end{gather}
% with  $\Gamma=
% \sqrt{8}\Omega(\rho_0)\eta_y |y_0|/w_0
% $, 
\begin{gather}
   Y^{(0, 1)}(t) = \frac{1\pm e^{-\Gamma^2 t^2/2} 
   \cos{[(\Omega_e-\Omega_s) t]}}
   {1\pm e^{-\Gamma^2 t^2/2}\cos{(\Omega_e t)}}y_0,   \label{eq:formulaBraggcomponents01y}\\ 
   \begin{aligned}
   \hbar K_y^{(0, 1)}(t)&= F_0 t,&
   F_0&=- y_0\hbar \Omega(\rho_0)/(w_0/2)^2.
   \label{eq:formulaBraggcomponents01K}
   \end{aligned}
\end{gather}
with  $\hbar\Gamma=
|F_0| \sigma_y$,
$\Omega_e=\Omega(\rho_0)(1-2\eta^2_z)$, 
$\Omega_s=4\eta^2_y \Omega(\rho_0)$ and  $y_0=Y^{(0)}(0)$.
The structure of the COM equations, \eqref{eq:formulaBraggcomponents01y}, \eqref{eq:formulaBraggcomponents01K} is reminiscent of 
ray-optics for a convex lens. In \eqref{eq:formulaBraggcomponents01y}, the effective Bragg-oscillation frequency $\Omega_e$ is not only a function of the initial two-photon Rabi frequency $\Omega(\rho_0)$, but it is reduced by $\eta_{z}=\sigma_z/w_0$ along the $z$-direction. The Bragg-oscillations decay with a Gaussian dephasing rate $\Gamma$, which depends on $\Omega(\rho_0)$, $w_0$, the offset $y_0$ and $\eta_y$ of the initial wave-packet in $y$-direction. Please note that the $y$-directional motion is also affected by the $z$-width $\sigma_z$ of the wave-packet, which is characteristic for non-separability.

The QUANTUS I/II experiments use double Bragg diffraction \cite{Giese2013} on a delta-kick-collimated $^{87}$Rb BEC with mass $m = \SI{1.4431e-25}{\kilogram}$ in free fall for AI. Typical wavelengths used for Gaussian laser beams are $\lambda=\SI{780}{\nano\meter}\ \text{or}\ \SI{1064}{\nano\meter}$, corresponding to detunings of GHz to THz from the atomic transition of the D$_2$-line. Bragg pulses shorter than a $\SI{1}{\milli\second}$ result in small changes in position and momentum of the wave packet \cite{Abend2016,Gebbe2021,Neumann2021}. The waists of Gaussian beams range from $w_0=\SIrange{33}{3100}{\micro\meter}$  \cite{Kanthak2021, kanthak2025,Kanthak2026Hybrid}. 
For this work, we chose a small waist $w_0=\SI{100}{\micro\meter}$ and, for simplicity, an isotropic BEC of size, $\sigma_{x,y,z}=\SI{10}{\micro\meter}$, resulting in a ratio, $\eta_{y,z} $ of 10$\%$. The $\pi$-pulse duration at the Gaussian laser center is $\tau_{\pi0}=\SI{264}{\micro\second}$ and a wavelength $\lambda_L=2\pi/k_L=\SI{780}{\nano\meter}$.

% together with light pulse duration it behaves as thin lens for diffraction wavelets ~\cite{Kanthak2021}. $\sigma=\SI{10}{\micro\meter}$~\cite{Muntinga2013a,Ahlers2016}. The wave optical phenomena discussed in this work is under the purview of single Bragg diffraction and should remain valid for DBD. The particular data used is mentioned in the figure captions. 

In the following discussion, we present full (3+1)D simulations of the GP equation and compare it to our analytical approximations.  Fig.~\ref{fig:expectation_value_bragg}, depicts 
the COM dynamics along the longitudinal and transverse direction starting with a decentered separable Gaussian wave-packet for 
$\tau_{\text{b}}=1.5 \tau_{\pi0}$ 
with the $\pi$-pulse duration, $\tau_{\pi 0}$ at the beam center.
Fig.~\ref{fig:expectation_value_bragg}(a) shows a quasi-conservation of the longitudinal wave-number $\Delta K^{(0/1)}_{x}(t)/k_L \approx 10^{-6}$. 
The average position of the zeroth-order component $X^{(0)}(t)$, shows a noticeable shift ($\approx \si{\micro\meter}$) compared to the free ballistic trajectory (red line, $-k_L$). Close to a 
$\pi$-pulse, the shift diverges, but this is  accompanied by a vanishing occupation. In contrast,  $X^{(1)}(t)$, shows a negligible drift from its initial position, which differs significantly from classical motion with $+k_L$ momentum.  
Thus, the two diffraction orders move asymmetrically in a BBS.

The transversal motion is shown in 
Fig.~\ref{fig:expectation_value_bragg}(c). It shows a counterintuitive resonant shift of $Y^{(0)}(t)$ away from the laser center, while the momentum is decreasing steadily in Fig. \ref{fig:expectation_value_bragg}(d). From \eqref{eq:formulaBraggcomponents01y}, we clearly see the dependence of this resonance on the width of the wavepacket as $\Omega_s \propto \eta^2_y$. 
Disregarding $\Omega_s$ eliminates the resonance. For $Y^{(1)}(t)$ the variation remains small. 
Remarkably, the shift is finite as $t\rightarrow +0$, but with vanishing occupation.  
% We have shown a plot in supplementary (see \cite{SM}), depicting the validity of the approximate relation, Eqs.\eqref{eq:formulaBraggcomponents01} along with full harmonic approximation, including all quadratic terms in the expanded optical dipole potential. 
% Till, $3/4 \tau_{\pi 0}$, it overlaps the full harmonic approximation plot (see \cite{SM}), and so the full numerical GPE solution plots as in Fig. ~\ref{fig:expectation_value_bragg}(c). 
% By looking at the Eqs. \eqref{eq:formulaBraggcomponents01}, we see the effect of Z-component on the dynamics of the Y-expectation values although the Gaussian wavefunctions are chosen to be separable initially. 
Fig.~\ref{fig:expectation_value_bragg}(d), depicts the wave-number of two diffraction orders $K^{(0, 1)}_y(t)$. They decrease linearly from an initial value $K^{(0)}_y(0)=0$ with a negative acceleration
\eqref{eq:formulaBraggcomponents01K}. The changes  are on the order of $\Delta K^{(0)}_y/k_L \approx 10^{-3}$ and are the main contributions for the violation of the Newtonian reflection laws for the beam angles $\theta_{\text{in}}\neq\theta_{\text{out}}$ \cite{Goos1947,GrossGoosHaehnchen2005}. 
The resonance in $K_y^{(0)}(t)$ of Fig. \ref{fig:expectation_value_bragg}(d) emerge from 
a  second order Taylor expansion of the potential \cite{SM}. 
% Also, $K_y^{(0)}(t)\neq K_y^{(1)}(t)$, as shown in Fig.~\ref{fig:expectation_value_bragg}(d), which is again the consequence of second order Taylor expansion of $V$.  
% The Eqs. \eqref{eq:formulaBraggcomponents01y} and \eqref{eq:formulaBraggcomponents01K} shows no extra shift or tilts for the centered wavepacket, and thus following the Newton's reflection law.  

\begin{figure}[htbp]
    \centering
	 \def\svgwidth{0.99\columnwidth}
     %% Creator: Inkscape 1.4.2 (ebf0e940d0, 2025-05-08), www.inkscape.org
%% Accompanies image file 'position_wavefunction_intensity_at_mp_finufft_free_66_time_of_free_120.pdf' (pdf, eps, ps)
\begingroup%
  \makeatletter%
  \providecommand\color[2][]{%
    \errmessage{(Inkscape) Color is used for the text in Inkscape, but the package 'color.sty' is not loaded}%
    \renewcommand\color[2][]{}%
  }%
  \providecommand\transparent[1]{%
    \errmessage{(Inkscape) Transparency is used (non-zero) for the text in Inkscape, but the package 'transparent.sty' is not loaded}%
    \renewcommand\transparent[1]{}%
  }%
  \providecommand\rotatebox[2]{#2}%
  \newcommand*\fsize{\dimexpr\f@size pt\relax}%
  \newcommand*\lineheight[1]{\fontsize{\fsize}{#1\fsize}\selectfont}%
  \ifx\svgwidth\undefined%
    \setlength{\unitlength}{234bp}%
    \ifx\svgscale\undefined%
      \relax%
    \else%
      \setlength{\unitlength}{\unitlength * \real{\svgscale}}%
    \fi%
  \else%
    \setlength{\unitlength}{\svgwidth}%
  \fi%
  \global\let\svgwidth\undefined%
  \global\let\svgscale\undefined%
  \makeatother%
  \begin{picture}(1,0.41692308)%
    \lineheight{1}%
    \setlength\tabcolsep{0pt}%
    \put(0,0){\includegraphics[width=\unitlength,page=1]{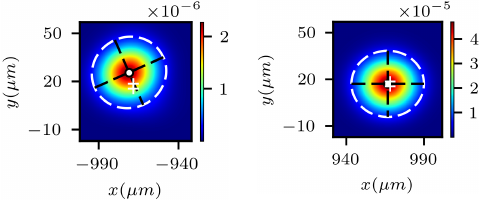}}%
    \put(0.84543816,0.15287556){\color[rgb]{1,1,1}\makebox(0,0)[lt]{\lineheight{1.25}\smash{\begin{tabular}[t]{l}$(b)$\end{tabular}}}}%
    \put(0.32367195,0.14705893){\color[rgb]{1,1,1}\makebox(0,0)[lt]{\lineheight{1.25}\smash{\begin{tabular}[t]{l}$(a)$\end{tabular}}}}%
  \end{picture}%
\endgroup%
 
\caption{
Position densities of
(a) $|\psi^{(0)}(x,y,z=0)|^2$ and 
(b) $|\psi^{(1)}(x,y,z=0)|^2$ 
after a total time $t=\tau_{\text{b}} + t_{\text{f}1}$ $=
0.98 \tau_{\pi0}+\SI{164.21}{\milli \second}$,  starting at 
$(0,20,0)\SI{ }{\, \micro\meter}$.
%with a Heisenberg time $t_H=\SI{272}{ms}$.
At $\tau_{\text{b}}$, the population fraction in $\psi^{(0)}(\tau_{\text{b}})$  is $n^{(0)}(\tau_{\text{b}})/N$ $\sim 5.3\%$.   
The COM position ($ \boldsymbol{R}^{(i)} $, $\circ$) of the wavelet and the individual COM positions of fragments of wavelets 
($\boldsymbol{R}^{(i)}_{j}$, $+$) in (a,b) are clearly shifted in (a).  
(Other data cf. Fig.~\ref{fig:expectation_value_bragg}).}
\label{fig:densities}
\end{figure}

\begin{figure}[htbp]
    \centering
	 \def\svgwidth{0.99\columnwidth}
     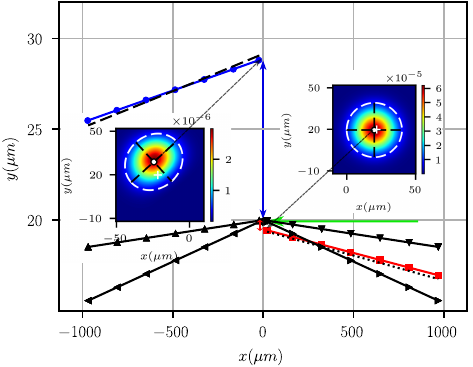   
    \caption{Ballistic evolution of the COM trajectories for the diffraction wave-packtes 
    in the $x-y$-plane at $z=0$ versus time $\SI{3.42}{\milli \second} <t<\SI{164.21}{\milli \second}$ after a Bragg-pulse of $\tau_{\text{b}}=0.98 \tau_{\pi0}$. Numerical simulations:
     incoming wavepacket 
     $\psi^{(0)}(t<0)$
     (\textcolor{green}{$\rightarrow$}), 
     outgoing wavepackets $\psi^{(0)}(t)$ 
     (\textcolor{blue}{$\bullet$}\textcolor{blue}{$\rightarrow$}),
    $\psi^{(1)}(t)$
    (\textcolor{red}{$\blacksquare$}\textcolor{red}{$\rightarrow$}), and fragments, 
    $\psi^{(0)}_{1}(t)$ 
    $(\blacktriangle)$, 
    $\psi^{(0)}_{3}(t)$
    $(\blacktriangleleft)$, 
    $\psi^{(1)}_{1}(t)$
    $(\blacktriangledown)$, 
    $\psi^{(1)}_{3}(t)$
    $(\blacktriangleright)$.  
    Analytical approximation for transverse positions $Y^{(0)}(t)$ (\textcolor{black}{\hdashrule[0.3ex]{2em}{1.0pt}{2pt}}) and $Y^{(1)}(t)$ (\textcolor{black}{\hdashrule[0.3ex]{1.5em}{1.5pt}{0.8pt}}) using the local second order Taylor approximation for the potentials $v_j(\rho,t)$.  
    Inset: same as Fig. \ref{fig:densities} at $t=t_{\text{f2}}$ after the Bragg pulse, exhibiting large elliptical deformation and rotation.
    Lateral shifts in COM for 
    $\psi^{(0)}(\tau_{\text{b}}+t_{\text{f2}})$ (\textcolor{blue}{$\updownarrow$}, blue)
    and $\psi^{(1)}(\tau_{\text{b}}+t_{\text{f2}})$ (\textcolor{red}{$\updownarrow$}, red). 
    Two different tilt angles w.r.t the  horizontally incoming wavepacket 
    $K^{(0)}_x(0) = -k_L$, $K^{(0)}_{y,z}(0) = 0$, emerge lifting the momentum degeneracy \eqref{eq:formulaBraggcomponents01K}, shown in Fig.~\ref{fig:expectation_value_bragg}(d).}
    \label{fig:trajectory}
\end{figure}

\textit{Splitting and distortion of wave-packets} 
From \eqref{eq:wavelet00}, \eqref{eq:wavelet11}, 
we see that the wave-packets are further split into the two evolving components corresponding to two eigen-potentials. 
Such a splitting distorts the densities of diffraction wavelets. 
In  Fig.~\ref{fig:densities}, we show the 2D densities 
$|\psi^{(0,1)}(x,y,z=0)|^2$ of the zeroth and first order diffraction wavelets after the Bragg-pulse $\tau_{\text{b}}=0.98 \, \tau_{\pi0}$, and a subsequent long free evolution period $t_{\text{f}1}=\SI{164.21}{\milli\second}$. 
This distorts an initially circular wavepacket into a tilted ellipse with half-axes $a>b$ and an aspect ratio 
$\varepsilon=\sqrt{a/b}$, which is shown by white dashed lines.  
They are determined by the eigenvalues of the covariance matrix 
$\langle \psi^{(0, 1)}|
\Delta \boldsymbol{R}\otimes
\Delta \boldsymbol{R} |\psi^{(0, 1)}\rangle$ 
with the deviation vector 
$\Delta \boldsymbol{R}=\boldsymbol{\hat{R}}-\langle\boldsymbol{\hat{R}}\rangle$. 
For the Figs.~\ref{fig:densities} (a,b), the aspect ratios read $\varepsilon=\num{1.07}$ 
and $\varepsilon=\num{1.10}$. 
The rotation angles of the major half-axes are
$\varphi=\SI{23.78}{\degree}$ and 
$\varphi=\SI{0.01}{\degree}$. 
Similarly, in the inset of Fig.~\ref{fig:trajectory}, we depict the density after a short free evolution $t_{\text{f}2}=\SI{3.42}{\milli\second}$, immediately after the Bragg pulse of Fig.~\ref{fig:densities}. 
% By this time the two diffraction orders are separated in the free space. The aspect ratio and tilt angle of the fitted ellipse for zeroth and first diffraction order in the inset of Fig.\ref{fig:trajectory} are $(1.15, \SI{42.36}{\degree})$ and $(1.02, \SI{0.0014}{\degree})$ respectively.

Scrutinizing the distortions in Fig.~\ref{fig:densities}, \ref{fig:trajectory}
(inset), reveals that the interference of
$|\psi^{(0, 1)}(x,y,z=0)|^2$ is maximized for a mirror pulse $\tau_{\pi0}$ and remains small for a 50/50 beam-splitter at $\tau_{\pi 0}/2$. White '+' symbols
mark the classical COM positions of the two fragments. The distortions are also present in momentum space \cite{SM}. 

% Due to the expansion rate of wavepackets being much larger than the separation rate between the centres of the two fragments (see \cite{SM}), the wavepackets are not separated even after a long free expansion time.  

%The classical motion of the pairwise fragments of the zeroth (up and left triangle line) and first (down and right triangle line) order diffraction wavelets is shown in Fig. \ref{fig:trajectory}.%

%Another aspect to understand here is that the fragmentation is not just due to evolution of the wavepackets in the two different eigenpotentials, $v_{1}(y,z,t), v_{3}(y,z,t)$. Without the spatial variation in the eigenpotentials, no fragmentation will be observed, but only a global phase variation, which is simply an ideal Bragg-Beam splitter with Gaussian wavelets evolving with $-k_l$ and $k_l$ momentum in longitudinal direction without any fragmentation in transverse direction. 

\textit{Goos-H\"anchen shifts and tilts} 
In Fig.~\ref{fig:trajectory}, we plot the  trajectories of freely evolving diffraction wavelets $\psi^{(i)}(t)$ and the individual fragments 
$\psi^{(i)}_{j}(t)$ for $t>\tau_{\text{b}} + t_{\text{f2}}$ with an initally left-moving decentered wavepacket.
%, as in  Fig.~\ref{fig:expectation_value_bragg}.
At this time, the Bragg-pulse is finished and the wave-packets do not overlap anymore.
The distinct slopes of the 
trajectories  $\bR{i}_{j}(t)$ $(\blacktriangle$, $\blacktriangleleft$, 
$\blacktriangledown$, $\blacktriangleright)$,
of each diffraction wavelet fragment are clearly  noticeable. 
The motion of the fragments 
$\psi^{(i)}_{j}(t)$, reflect the different momentum kicks $\Delta p_j=-\nabla v_j \, \tau_{\text{b}}$
imparted by the BBS potentials \eqref{eq:optical_potentialBraggbasis},
according to the Ehrenfest theorem.
However, the two $\psi^{(i)}(t)$ diffraction wavepackets 
(blue filled circle, red square lines) 
are tilted and shifted differently.  
This is confirmed by numerical GP simulations
(blue filled circle, red filled square) and analytical approximations
(black dashed and dotted) 
 with tiny deviations in tilt and shift as discussed in 
 Fig.~\ref{fig:expectation_value_bragg}. 
 In light optics, these shifts and tilts are known as Goos-H\"anchen effect 
\cite{Goos1947,GrossGoosHaehnchen2005}. In the Fig.~\ref{fig:trajectory}, for short free evolution 
duration, the shift of $\Delta Y^{(0)}(\tau_{\text{b}}+t_{\text{f}2})=\SI{8.80}{\micro\meter}$ is comparable to the wavepacket width. Simulation data for 
$\pi/2$ BBS and a subsequent free evolution time, $t_{\text{f}3}=\SI{1000}{\milli\second}$ with total time, $t_{3}=\tau_{\pi 0/2}+t_{\text{f}3}$, gives the shifts of actual positions from classically predicted positions, $(X_{c}^{(0/1)}(t_3), Y_{c}^{(0/1)}(t_3))$.  Under the assumption of $K^{(0,1)}_y(\tau_b)=0$ and for our chosen data in Fig.~\ref{fig:expectation_value_bragg} these shifts are $\Delta X^{(0)}(t_3)=X^{(0)}(t_3)-X_{c}^{(0)}(t_3)= -\SI{0.14}{\micro\meter}$, $\Delta X^{(1)}(t_3)=-\SI{0.87}{\micro\meter}$, $\Delta Y^{(0)}(t_3)= -\SI{7.4}{\micro\meter}$, $\Delta Y^{(1)}(t_3)=-\SI{11.1}{\micro\meter}$. These are significant shifts compared to the wavelength $\lambda_L$ and $\sigma$. It results in asymmetric actual positions of wavepackets as opposed to symmetric classical trajectories.

% for our chosen data in Fig. \ref{fig:expectation_value_bragg}, $X^{(0)}(t_3)= -\SI{5889.07}{\micro\meter}$, 
% $X^{(1)}(t_3)= \SI{5888.16}{\micro\meter}$, $Y^{(0)}(t_3)= \SI{12.60}{\micro\meter}$, 
% $Y^{(1)}(t_3)= \SI{11.10}{\micro\meter}$ 
% as opposed to classically predicted positions, under the assumption of $K^{(0,1)}_y(\tau_b)=0$, gives $X^{(0)}(t_3)= -\SI{5888.93}{\micro\meter}=-X^{(1)}(t_3)$, 
% $Y^{(0)}(t_3)= Y^{(1)}(t_3)
% =\SI{20}{\micro\meter}$. 

 % For $\pi/2$ BBS, the extra gap of $|Y^{(0)}(t)-Y^{(1)}(t)|=\SI{1.5}{\micro\meter}$ and some extra tilt of $10^{-3}k_L$ over the expected classical motion will be observed, \eqref{eq:formulaBraggcomponents01y} and \eqref{eq:formulaBraggcomponents01K}. 
\emph{Where is "nothing" and how fast does "it" move?}
This conundrum arises 
from considering the 
trajectory of the reflected diffraction wavepacket 
$\psi^{(1)}(t)$ for very short Bragg-pulses 
$t \ll \tau_{\pi0}$. Then, 
one observes a sudden shift
\begin{align}
\label{eq:initpositiony}
    Y^{(1)}(t)= 
    [1-
    2 \Omega_s\Omega_e/(\Omega^2_e+\Gamma^2)]y_0<y_0
\end{align} as seen in Fig.~\ref{fig:expectation_value_bragg}(c). Mathematically, this follows
from a $"0/0"$ 
de L'Hôpital limit 
\eqref{eq:formulaBraggcomponents01y}.
But in reality, there are only few particles 
in $n^{(1)}(t)\ll 1$.
This sudden shift is purely an interference effect arising from the finite size of matter-wave packet and of laser beam 
$\eta_y=\sigma_y/w_0$. 
In particular, for an initial transverse displacement of 
$Y^{(0)}(0)=\SI{20}{\micro\meter}$, 
the shift for $t\ll \tau_{\text{b}}$ 
is $Y^{(0)}(0)-Y^{(1)}(t)=\SI{1.6}{\micro\meter}< \sigma_y=\SI{10}{\micro \meter}$, for the data given in Fig.~\ref{fig:expectation_value_bragg}(c). 
If the wavepacket is perfectly centered initially, i.\,e., $X^{(0)}(0)=Y^{(0)}(0)=0$, then no shifts occur \eqref{eq:initpositiony}. 
For very wide laser-beams $w_0\gg \sigma_y, y_0$, 
the initial shift vanishes 
$Y^{(0)}(0)-Y^{(1)}(t) \rightarrow 0$ and meets  expectations. 
Similarly shifts can arise in the longitudinal 
direction. However, as $x_\mathcal{R}\gg1$, 
the resulting shifts $|X^{(1)}(t)-X^{(0)}(0)| \rightarrow 0 $.

\textit{Summary} We analyzed Bragg scattering of a BEC in a three-dimensional optical dipole potential. 
The non-separability of the 3D optical dipole 
potential and the transversal intensity 
variation of the laser profile coherently splits the 
two moving diffraction wavelets into four fragments.
To explain these \emph{fine structures} in Bragg-scattering, we have used a two-mode model of BBS. 
The wavefunction consist of a superposition of 
products of freely evolving longitudinal Gaussians moving with opposite momenta times two-component spinors in the transversal direction. 
Analytical results with this ansatz agrees with 
 full (3+1)D numerical simulation for the non-interacting GP-equation.
% The superposition of subfragments 
% moving in
% two distinct  BBS-potentials 
% leads to different individual spatial shifts, directional tilts and relative phases. 
In the ballistic evolution, the superposition of the four fragments leads to distorted wave-packet densities, anomalously shifted  and tilted trajectories of the two Bragg-diffraction wavelets. This is akin to the  Goos-H\"anchen effect in light optics. 

Decentering is a generic 
error, which occurs randomly in repetitions of the same interferometry experiment. 
By using $M$ sequences of Bragg-pulses, 
the spatial decentering, the directional tilting of the Bragg-diffraction wave-packets is enhanced. Moreover, there is a geometric progression $\sim 4^M$ of the matter-wave fragmentation after each individual BBS. This is relevant for LMT pulses in long baseline- or time-of-flight matter-wave interferometry \cite{Becker2018, Frye2021} in space, where hundreds of pulses are applied and obfuscate optimal fringe visibility.

\textit{Acknowledgments} We thank Wolfang P. Schleich for many fruitful discussions. This work is supported by the DLR German Aerospace Center with funds provided by the Federal Ministry for Research, Technology and Space Exploration (BMFTR) due to an enactment of the German Bundestag under grant nos. 50WM2450B (M.K., S.K.) and 50WM2450E (A.M., R.W., A.A., E.M.R., S.A.). 

\textit{Data availability--}The data are available from the authors upon reasonable request.

\bibliography{refs}

%%%%%%%%%%%%%%%%%%%%%%%%%%%%%%% Supplementary %%%%%%%%%%%%%%%%%%%%%%%%%%

% ==============================================================================
% =========================== SUPPLEMENTAL MATERIAL ============================
% ==============================================================================

\clearpage
\onecolumngrid

% \begin{center}
% \textbf{\large Supplementary information: Fragmentation, deformation, tilts and shifts in matter-wave Bragg beam-splitters}
% \end{center}

% \newpage

% \onecolumngrid
% \newpage 

\section*{Supplemental Material:
Fine Structures in  Bragg Scattering}
Abhay Mishra$^*$ , Adam Abdalla, Oleksandr V. Marchukov, Simon Kanthak, Markus Krutzik, Sven Abend, Ernst M. Rasel, and Reinhold Walser
\vspace*{0.5cm}
% \title{Supplemental Material for: ``Fragmentation, deformation, tilts and shifts in matter-wave Bragg beam-splitters''}

% \author{Abhay Mishra}
% \email{Abhay.Mishra@tu-darmstadt.de}
% % \affiliation{Fraunhofer Institute for Technological Trend Analysis INT, Appelsgarten 2, 53879 Euskirchen, Germany}
% \author{Adam Abdalla}
% \author{Olexandr Marchukov}
% %\affiliation{A}
% \author{XXX}
% %\affiliation{B}
% \author{Reinhold Walser}
% \affiliation{Institut für Angewandte Physik, Technische Universität Darmstadt, 64289 Darmstadt, Germany}

% \maketitle
\twocolumngrid

% ---------- Prefix an "S" to all equations, figures, tables and reset the counters ----------
\setcounter{equation}{0}
\setcounter{figure}{0}
\setcounter{table}{0}
\setcounter{page}{1}
\makeatletter
\renewcommand{\theequation}{S\arabic{equation}}
\renewcommand{\thefigure}{S\arabic{figure}}
\renewcommand{\bibnumfmt}[1]{[S#1]}
%\renewcommand{\citenumfont}[1]{S#1}
% -------------------------------------------------------------------------------------------

%\section{\label{sec:model} Evolution of Fragments in two Eigenpotential}
\subsection{Evolution of fragments in eigen-potential}
We can find the eigenvectors  $\boldsymbol{w}_{j}$ and eigenvalues
of the potential matrix \eqref{eq:optical_potentialBraggbasis} as,
\begin{align}
\mathsf{V}(\rho,t)\,\boldsymbol{w}_{j}=v_{j}(\rho,t)\,\boldsymbol{w}_{j},
\qquad j\in\{1,3\}.
\end{align}

The only position dependence of $\mathsf{V}$ is the overall scalar factor
$\Omega(y,z,t)$, thus the eigenvectors $\boldsymbol{w}_{j}$ are independent of $(y,z,t)$.
The adiabatic potentials \cite{marksteiner1995localization} read
\begin{align}
\label{eq:adiabaticpotential1}
v_{1}(\rho,t)&= -\hbar\left[1-\frac{e^{-\gamma (t)}}{2}\right]
\Omega(\rho,t)\approx  
-\frac{\hbar\Omega(\rho,t)}{2},\\
\label{eq:adiabaticpotential3}
v_{3}(\rho,t)&= 
-\hbar\left[
1+\frac{e^{-\gamma (t)}}{2}\right]
\Omega(\rho,t)\approx -3\frac{\hbar\Omega(\rho,t)}{2},
\end{align}

\begin{figure}[h]
    \centering
	 \def\svgwidth{0.9\columnwidth}
     %\import{figures}{opt_dip_pot_and_eigpotentials_8.055_2_paper.pdf_tex}
     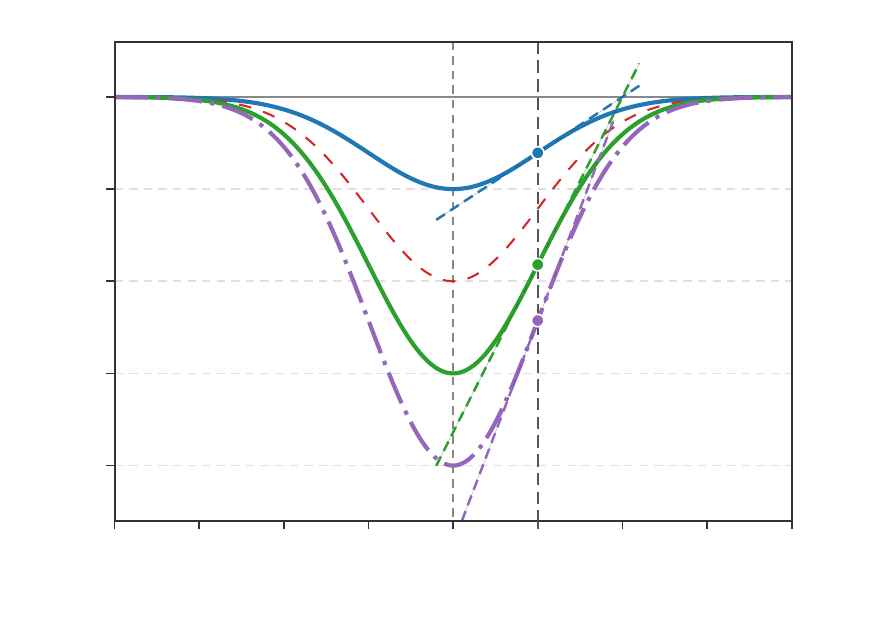 
\caption{All optical dipole potentials $v_j(y)$ 
appearing in the discussion  with $1\leq j \leq 4$:
 $v_4(\rho)=-2 \hbar\Omega(\rho)=v_1(y)+v_3(y)$ 
 \eqref{eq:V2photon}, 
 $v_2(\rho)=-\hbar\Omega(\rho)=v_3(y)-v_1(y)$
 \eqref{eq:optical_potentialBraggbasis},
  $v_1(y)=-\hbar\Omega(y)/2$ 
  \eqref{eq:adiabaticpotential} and
  $v_3(y)=-3\hbar\Omega(y)/2$ 
  \eqref{eq:adiabaticpotential3},
in which the wave packet fragments move classically. Off-center $y_0\neq 0$, 
all gradients are distinct, which is shown at the turning point $y=w_0/2$.   
%The black circles indicate the initial positions $y_0 = \{0, 0.2\} w_0$ that we use in the simulations
}
\label{fig:optical_dipole_potentials}
\end{figure}

For short Bragg-pulses $t\ll T_s$, the attenuation factor $\gamma(t)=(t/T_s)^2/2$ can be disregarded. 
The matrix formed by the eigenvectors
{
\begin{align}
W=\bigl[\boldsymbol{w}_{1},\boldsymbol{w}_{3}\bigr]
=\frac{1}{\sqrt2}
\begin{pmatrix}
1 & 1\\
-\,e^{-2i\theta} & \;e^{-2i\theta}
\end{pmatrix},
\end{align}}
is unitary  and 
$\mathsf{W}^\dagger\mathsf{V}\mathsf{W}=\operatorname{diag}(v_{1},v_{3})$. We will now transform Eq.~\eqref{eq:TDSEspinor}, to the dressed basis and define the dressed‑state transverse spinor,
\begin{align}
\boldsymbol{\chi}(t)&=W\boldsymbol{\Phi}(t)
&
\boldsymbol{\Phi}(t)=
\begin{pmatrix}
\phi_1, &
\phi_3
\end{pmatrix}^\top.
\end{align}
Inserting this into \eqref{eq:TDSEspinor} gives exactly
\begin{align}
i\hbar{\partial_t}\boldsymbol{\Phi}&=\mathsf{H}'\boldsymbol{\Phi},
\end{align}
introducing the Hamiltonian operators with the components $j\in\{1,3\}$.
\begin{align}
\mathsf{H}'(t)&=\mathsf{W}^\dagger \mathsf{H}(t) \mathsf{W}=
\begin{pmatrix}
H'_{1} &\delta \\
\delta & H'_{3}
\end{pmatrix}\\
H'_{j}(t)&= \frac{\boldsymbol{p}_\perp ^{2}}{2m}+v_{j}(\rho,t),
\end{align}
This relation is exact without an adiabatic approximation \cite{marksteiner1995localization}.
In the original frame the time evolution reads
\begin{align}
\boldsymbol{\chi}{(t)}&=\mathsf{W}
\mathsf{U}'(t)
\mathsf{W}^\dagger
\boldsymbol{\chi}(0),
&
 \mathsf{U}'(t)&=
 \mathcal{T}
e^{-i 
\int_{0}^t 
\text{d}\tau
\mathsf{H}'(\tau)/\hbar}.
\end{align}

The physics becomes simple for resonant Bragg-scattering with $\delta=0$. With the definition of  the propagated diffraction fragments  for $i\in\{0,1\}$ and $j\in\{1,3\}$
\begin{align}
\chi_j^{(i)}(t)&=
U_j(t)
\chi^{(i)}(0),
&
 U_j(t)&=\mathcal{T}
e^{-i 
\int_{0}^t 
\text{d}\tau
H'_{j}(\tau)/\hbar
}
\end{align}
one finds the solution for the zeroth and first diffraction order
$\psi^{(0,1)}$ in the transverse direction as given by \eqref{eq:wavelet01}.

% In the Cartesian coordinate, 3D wavefunction for the two diffraction orders, $\psi^{(0,1)}$ are given by,
% \begin{align}
% \label{eq:wavelet01D}
% \psi^{(0/1)}(\br,t)&=
% u^{(0/1)}(x,t)\frac{
% \chi^{(0/1)}_{1}(y,z,t) +\chi^{(0/1)}_{3}(y,z,t) 
% }{2}\notag\\
% &-
% u^{(0/1)}(x,t)\frac{
% \chi^{(1/0)}_{1}(y,z,t) -\chi^{(1/0)}_{3}(y,z,t) 
% }{2 e^{\mp2i\theta (t)}}
% \end{align}
% We can assume that the first diffraction order is initially $\psi^{(1)}(\br,0) =0$. Then, 
% $\chi^{(1)}_{1,3}(y,z,0) =0$ results in, 
% \begin{align}
% \label{eq:maineq}
% \psi^{(0)}(\br,t)&=
% u^{(0)}(x,t)\frac{
% \chi^{(0)}_{1}(y,z,t) +\chi^{(0)}_3(y,z,t) 
% }{2}\\
% \psi^{(1)}(\br,t)&=-u^{(1)}(x,t)\frac{
% \chi^{(0)}_{1}(y,z,t) -\chi^{(0)}_3(y,z,t) 
% }{2e^{2i\theta (t)}}
% \end{align}
\subsection{Taylor expansion of optical dipole potential}
After turning-on the Bragg-pulse, both diffraction orders split up transversaly. They evolve within two distinct adiabatic potentials $v_{1/3}(\br,t)$  \eqref{eq:adiabaticpotential}.
The  Gaussian laser beam \eqref{eq:twophotonrabi} is cylindrically symmetric 
\begin{align}
\label{eq:laserLemma}
    \Omega(y,z,t)&=\Omega_0(t) e^{-2 \frac{y^2+z^2}{w_0^2}}.
\end{align}
 Then, for a step pulse in time and a second order Taylor expansion around $(y_0\geq 0 ,z_0=0)$, one finds 
% \begin{align}
% \label{eq:quadexpansion}
%  \Omega(y,z,t)&\approx\; \Omega(y_0,z_0)
% - \frac{4\Omega(y_0,z_0,t)}{w_0^2}(y_0(y-y_0)+z_0(z-z_0))
% + \frac{\Omega(y_0,z_0,t)}{2}
% \left(-\frac{4}{w_0^2} + \frac{16y_0^2}{w_0^4}\right)(y-y_0)^2\notag\\
% &+ \frac{\Omega(y_0,z_0,t)}{2}
% \left(-\frac{4}{w_0^2} + \frac{16z_0^2}{w_0^4}\right)(z-z_0)^2
% +\Omega(y_0,z_0,t)
% \frac{16z_0 y_0}{w_0^4}(y-y_0)(z-z_0)
% \end{align}
\begin{align}
\label{eq:quadexpansion_2}
 \Omega(y,z)&\approx\; 
 \Omega(\rho_0)
 \left[1- \mu_0\frac{2\Delta y}{w_0}
- \left(1-\mu^2_0\right)
\frac{2\Delta y^2}{w^2_0}
-\frac{2\Delta z^2}{w_0^2}\right]\notag\\
&= \Omega_{\text{eff}}
-2\Omega_{c}\frac{(y-y_{\text{eff}})^2}{w^2_0}
-2\Omega(\rho_0)\frac{\Delta z^2}{w_0^2}  
\end{align}
with increments $\Delta y=y-y_0$, $\Delta z=z-z_0$, a scaled offset $\mu_0= 2y_0/w_0$  and a shift $y_{\text{eff}}=-y_0\mu^2_0/(1-\mu_0^2)$,
\begin{align}
   &\Omega_{\text{eff}}(\rho_0)=\Omega(\rho_0)\frac{1-\mu^2_0/2}{1-\mu^2_0},\notag\\
   &\Omega_{c}(\rho_0)=\Omega(\rho_0)(1-\mu^2_0),\notag
\end{align}
which is valid upto the turning point, $y_0=w_0/2$.
Using \eqref{eq:quadexpansion_2}, we obtain separable harmonic traps in $y, z$, 
\begin{align}
    \label{eq:eigenpotential1}
    v_j(y, z)&=-\frac{j}{2}\hbar\Omega(y, z)=v_{jy}(y)+v_{jz}(z),\\
    &=v_{j0} +\frac{m \omega_{jy}^2}{2} (y-y_{\text{eff}})^2
    +\frac{m \omega_{jz}^2}{2} \Delta z^2.
    \label{eq:eigenpotential11}
    % v_3(y, z, t)&=-3\hbar\Omega(y, z, t)/2
    % =v_{30}(t) +\frac{m \omega_{3y}^2}{2} (y-y_{\text{eff}})^2\notag\\
    % &+\frac{m \omega_{3z}^2}{2} \Delta z^2.    \label{eq:eigenpotential3}
\end{align}
Here, the energy-offset and frequencies denote
\begin{align}
    &v_{j0}=-\frac{j}{2}\hbar\Omega_{\text{eff}}(\rho_0),~~
    \omega_{jy}=\sqrt{\frac{j2\hbar\Omega_c(\rho_0)}{m w^2_0}},\notag\\
    &\omega_{jz}=\sqrt{\frac{j2\hbar\Omega(\rho_0)}{m w^2_0}}
\end{align}
where, $\Omega(\rho_0)>0$ and $y_0<w_0/2,$.
The separable Hamiltonian opertors in y and z, $\hat{H}=\hat{H}_y+\hat{H}_z$ with,
\begin{align}
    &\hat{H}_y=\frac{\hat {p_y}^{2}}{2m}+v_{jy}
    \label{eq:Hy},\\
    &\hat{H}_z=\frac{\hat {p_y}^{2}}{2m}+v_{jz},
    \label{eq:Hz}
\end{align}
For a separable harmonic oscillator potential in the transverse direction \eqref{eq:quadexpansion_2}, the transverse spinor ($\boldsymbol{\chi}$) can be written in the product form as,
\begin{align}
    \chi^{(0)}_i(y,z,t)=\alpha_i(y,t) \beta_i(z,t), 
\end{align}
with $i \in \{1,3\}$.
This gives the total wavefunction as, 
\begin{align}
\label{eq:psieq0}
\psi^{(0)}(\br,t)=&u^{(0)}(x,t) 
\left[\alpha_{1}(y,t)\beta_{1}(z,t) \right.\notag\\
&\left.+\alpha_3(y,t) \beta_3(z,t)\right]/2, \\
\psi^{(1)}(\br,t)=&u^{(1)}(x,t) \left[\alpha_{3}(y,t)\beta_{3}(z,t) \right.\notag\\
&\left.-\alpha_1(y,t) \beta_1(z,t)\right]/(2e^{2i\theta (t)}),
\label{eq:psieq1}
\end{align}
\subsection{Low energy harmonic excitations}
The harmonic approximation around the origin
% \begin{align}
% \label{eq:quadexpansionorigin}
%  \Omega(\rho)&\approx
%  \Omega_0
%  \left[
%  1- \frac{2\rho^2}{w_0^2} \right].
% \end{align}
gives two cylindrically symmetric potentials 
\begin{align}
v_j(\rho)&=-\frac{j\hbar}{2}\Omega(\rho)
=v_{0j}
+\frac{ m \omega_j^2}{2}\rho^2, 
\end{align}
with offsets and frequencies  for $j=\{1,3\}$
\begin{align}
v_{0j}&=-\frac{j\hbar\Omega_0}{2}, 
&
\omega_j&=\sqrt{j\Omega_0\omega_0},
&
\omega_0&=\frac{2\hbar}{m w_0^2}.    
\end{align}
The solution of the Schrödinger equation for the two-dimensional harmonic oscillator gives generate energies
\begin{align}
\varepsilon_{j,n}
=
v_{0j}+
\hbar \omega_j(n+1),
\end{align}
with  quantum numbers $n=2 n_r+|\mu|, n_r\in \mathbb{N}_0$ and 
$\mu=0,\pm 1,\pm 2,\ldots$
Thus, the total spectrum of the spinorial Schrödinger equation
\eqref{eq:TDSEspinor} is a superposition of linear spectra.
The energies $\varepsilon_{1,n_c}=\varepsilon_{1,n_c}$
cross at 
\begin{align}
n_c
=
\frac{1}{\sqrt{3}-1}
\sqrt{\frac{\Omega_0}{\omega_0}}-1.
\end{align}
Provided that $n_c$ is integer, there is another degeneracy.
For completeness, the eigen-functions are Gauss-Laguerre modes
\begin{gather}
\chi_{n_r,m}^{(j)}(\rho,\varphi)
=
\mathcal{N}
\left(\frac{\rho}{a_j}\right)^{|m|}
e^{-\frac{\rho^2}{2a_j^2}}
L_{n_r}^{|m|}\left(\frac{\rho^2}{a_j^2}\right)
e^{im\varphi},\notag\\
\begin{aligned}
\mathcal{N}&=\sqrt{
\frac{n_r!}{\pi a_j^2(n_r+|m|)!}
},     
&
a_j&=\sqrt{\frac{\hbar}{m \omega_j}}.
\end{aligned}
\end{gather}

\subsection{Quadratic forms}
Complex valued quadratic forms with $\bxi\in \mathbb{C}^n$,
\begin{align}
\label{eq:quadraticform}
    \Theta_{[\Asf,\bb,c]}(\bxi)
    =&\tfrac{1}{2}\bxi \Asf \bxi+
    \bxi\bb+c
\end{align}
are defined by symmetric matrices 
$\Asf=\Asf^\top\in\mathbb{C}^{n\times n}$,
displacement vectors
$\bb\in \mathbb{C}^{n}$ and constants $c\in \mathbb{C}$. A prototypical diffraction wavelet is given 
simply as a squeezed coherent state \cite{schroedingerV1926,Schleich2001,Knight2004},
\begin{align}
\label{eq:wavelets_ansatz}
u(\br) &=  
		e^{-\left[
        \frac{1}{2}(\br-\boldsymbol{R}) (\Gsf/2) (\br-\boldsymbol{R})
        -i\boldsymbol{K}(\br-\boldsymbol{R})
        +\frac{\eta}{2}+i\phi\right]}\\
  &=
e^{-\Theta_{[\Asf,\bb,c]}(\br- \boldsymbol{R})},\label{eq:wavelets_ansatzGaussian}\\
[\Asf,\bb,c]&=[\Gsf/2,-i\boldsymbol{K},\eta/2+i\phi],
\end{align}
with a standardized, quadratic, complex phase exponent $\Theta_{[\Asf,\bb,c]}(\br- \boldsymbol{R})$. 

The integral of Gaussian form \eqref{eq:wavelets_ansatzGaussian} reads,  
\begin{align}
\label{eq:gaussnormalization}
    \mathcal{Z}^{(0)}_{[\Asf,\bb,c]}
    &=\int_{\mathbb{R}^n}
    \text{d}^n \xi\,
    e^{-\Theta_{[\Asf,\bb,c]}(\bxi)}\notag\\
    &=e^{ \bb (2\Asf)^{-1} \bb-c-\ln{ \sqrt{|\Asf/2 \pi|}}}\\
    &=   e^{-\Theta_{[\overline{\Asf},\overline{\bb},\overline{c}]}(\bb)}\\
    [\overline{\Asf},\overline{\bb},\overline{c}]
    &=[-\Asf^{-1},0,c+\ln{ \sqrt{|\Asf/2 \pi|}}],
\end{align}
where $|.|$ denotes a determinant.
It exists \cite{zinn2005path,stoof2008ultracold},
provided  the real part $\Asf_r>0$ is positive-definite. 
Analogously, the overlap integral of $M$ displaced Gaussian functions reads
\begin{align}
\label{eq:overlapintM}
\int_{\mathbb{R}^n} 
    \text{d}^n \xi\,
    e^{-\Theta_{1} (\bxi - \bxi_1)}
    e^{-\Theta_{2} (\bxi - \bxi_2)}
    \cdots
    e^{-\Theta_{M} (\bxi - \bxi_M)}\nonumber\\
=\int_{\mathbb{R}^n} 
    \text{d}^n \xi\,
    e^{-\sum_{m=1}^M\Theta_{m} (\bxi - \bxi_m)}=
    \mathcal{Z}^{(0)}_{[A,\bb,c]}
\end{align}
following the superposition rule,
\begin{gather}
\label{eq:shift_quadratic_form}
 \Theta_{[\Asf,\bb,c]}(\bxi) =
    \sum_{m=1}^M\Theta_{m} (\bxi - \bxi_m)\\
    \label{eq:superM}
    \left[\Asf,\bb,c\right]= 
    \sum_{m=1}^M
    \left[
     \Asf_m ,
     \bb_m-\Asf_m \bxi_m,
  \Theta_{m} ( - \bxi_m)\right].
\end{gather}
Here $[\Asf_m,\bb_m, c_m]$ are the coefficients for each displaced Gaussian function in \eqref{eq:overlapintM}. 
\subsection{One dimensional harmonic oscillator}
The Hamiltonian of a 1D harmonic oscillator shifted by an offset of $y_{\text{eff}}$ is given by,
\begin{align}
    \hat{H} = \frac{\hat{p}^{\,2}}{2m} +v_{0}+\frac{1}{2} m \omega^2 (y-y_{\text{f}})^2 .
\end{align}
We assume that the initial state is a normalized Gaussian wavepacket, placed at $y_0$ with momentum $p_{0y}=\hbar k_{0y}$. It is given in the quadratic form as,
\begin{align}
\label{eq:Gaussianansatz}
    \chi_0(y)&=\exp{\left[-\Theta_{[A, b, c]}(y-y_{0})\right]},\\
    [A,b,c] &=[\frac{G_{0y}}{2}, -i k_{0y}, -\frac{1}{4}\log \frac{G_{r0y}}{2\pi}]
    \label{eq:GaussianansatzAbc}
\end{align}
where, $G_{r0y}$ is the real part of $G_{0y}$.
The solution of the classical Hamiltonian equations are, 
\begin{equation}
\label{eq:center}
\begin{pmatrix}y_c (t)\\ p_{c} (t)\end{pmatrix}
=
\begin{pmatrix}\mathcal{A}(t)&\mathcal{B}(t)\\ \mathcal{C}(t)&\mathcal{D}(t)\end{pmatrix}
\begin{pmatrix}y_0-y_{\text{f}}\\ p_{0y}\end{pmatrix}+\begin{pmatrix}y_{\text{f}}\\ 0\end{pmatrix},
\end{equation}
where,
\begin{align}
\begin{pmatrix}
\mathcal{A}(t)&\mathcal{B}(t)\\ 
\mathcal{C}(t)&\mathcal{D}(t)
\end{pmatrix}&=
\begin{pmatrix}
    \cos{(\omega t)}, &
    \frac{\sin{(\omega t)}}{m\omega},\\
    -m\omega\sin{(\omega t)},&
    \cos{(\omega t)}
    \end{pmatrix}.
\end{align}

The evolved Gaussian wavepacket can be written as,
\begin{align}
\label{eq:Greensfunctionform}
\chi(y,t)&=\int \text{d}y' \,U(y-y_{\text{f}},y'-y_{\text{f}},t)\chi_0(y'),
\end{align}
which is a convolution integral with the Green's function,
\begin{align}
&U(\xi,\xi',t)
=
\frac{e^{i
\left(\mathcal{A}(t)\left[\xi^2+\xi'^2\right]
-2\xi\xi'\right)/2\hbar\mathcal{B}(t)}}{\sqrt{2\pi i\hbar\,\mathcal{B}(t)}}.
\end{align}
Gaussian convolution integrals \cite{zinn2005path} results in Gaussian functions with time dependent parameters,
\begin{align}
\label{eq:psi_final}
\chi(y,t) &= \exp{\left[-\Theta_{[A,b,c]}(y-y_c(t))\right]} \\
[A,b,c]=&[\frac{G(t)}{2},-i k_{c}(t),
-\frac{1}{4}\log \frac{G_{r0y}}{2\pi}\notag \\
&+\log{[\mathcal{A}+i\frac{G_{0y}}{2}\mathcal{B}]}+i \phi(t)]
\label{eq:psi_final_Abc}
\end{align}
where, $k_c(t)=p_c(t)/\hbar $ and a dynamical phase
\begin{align}
\phi(t)& = \frac{v_{01}}{\hbar} t-(k_{0y} y_{0} \mathcal{B} \mathcal{C}+\frac{k^{2}_{0y}}{2}\mathcal{B}\mathcal{D}+\frac{y^{2}_{0}}{2}\mathcal{A}\mathcal{C}),
\end{align}
Finally, the complex $Q(t)=2/iG(t)$ parameter satisfies 
a fractional linear map from $Q(0) \rightarrow Q(t)$,
\begin{align}
Q(t)& =\frac{\mathcal{A}Q(0)+\mathcal{B}}{\mathcal{C}Q(0)+\mathcal{D}} \label{eq:ABCDlaw},
\end{align}
which is commonly known as the "ABCD" law.

% The centroid follows the classical symplectic map with $p_c(t)=\hbar k_c(t)$, and $p_{0y}=\hbar k_{0y}$:
% \begin{equation}
% \label{eq:center}
% \begin{pmatrix}y_c (t)-y_{\text{eff}}\\ p_{c} (t)\end{pmatrix}
% =
% \begin{pmatrix}\mathcal{A}&\mathcal{B}\\ \mathcal{C}&\mathcal{D}\end{pmatrix}
% \begin{pmatrix}y_0-y_{\text{eff}}\\ p_{0y}\end{pmatrix},
% \end{equation}
% where,
% \begin{align}
%     \mathcal{A}&=\cos{(\omega t)}, ~~~
%     \mathcal{B}=\frac{\sin{(\omega t)}}{m\omega},\notag\\
%     \mathcal{C}&=-m\omega\sin{(\omega t)},~~~
%     \mathcal{D}=\cos{(\omega t)}
% \end{align}

\subsection{Expectation values for subensembles}
 Using \eqref{eq:psieq0} and \eqref{eq:psieq1}, one finds
 \begin{align}
 \label{eq:exp0}
&Y^{(0, 1)}(t) =\frac{\bra{\psi^{(0, 1)}(t)} \hat{y} \ket{\psi^{(0, 1)}(t)}}{n^{(0, 1)}(t)},\\
 \label{eq:expN01}
 &n^{(0, 1)}(t)=\|\psi^{(0, 1)}(t)\|^{2}= \notag\\
 &= \frac{N}{2}(1\pm\Re[\langle \alpha_{1}(t)|\alpha_{3}(t)\rangle \langle \beta_{1}(t)|\beta_{3}(t)\rangle]),\\
&\bra{\psi^{(0, 1)}(t)} \hat{y} \ket{\psi^{(0, 1)}(t)}=\notag\\
 &= \frac{N}{4}(\bra{\alpha_{1}(t)} \hat{y} \ket{\alpha_{1}(t)}+\bra{\alpha_{3}(t)} \hat{y} \ket{\alpha_{3}(t)})\notag\label{eq:expY01}\\
 &\pm\frac{N}{2}(\Re[\langle \alpha_{1}(t)|\hat{y}|\alpha_{3}(t)\rangle \langle \beta_{1}(t)|\beta_{3}(t)\rangle]).
 \end{align}
 Similarly for $K_y^{(0,1)}(t)$ also we obtain.
 \subsection{Linear approximation of optical dipole potential}
We assume now a displaced wavepacket, $y_0>0$, where linear approximation to optical potential is dominant \eqref{eq:quadexpansion_2},
\begin{align}
\label{eq:quadexpansion_4}
 \Omega(y,z)\approx\; \Omega(\rho_0)
\left[1- \frac{4y_0 \Delta y}{w_0^2}
-\frac{2\Delta z^2}{w_0^2}\right].  
\end{align}
This approximation leads to separable potential, 
$v(y,z)=-\hbar \Omega(y,z)$  
such that, $v_0=-\hbar\Omega(\rho_0) $, 
$F_0=-\hbar\Omega(\rho_0)y_0/(w_0/2)^2$, and $\omega^2_z=\hbar\Omega(\rho_0)/(m (w_0/2)^2)$.
The time evolution of a wavepacket in the linear potential is determined by the Hamiltonian,
\begin{align}
    \hat{H}_y&= \frac{\hat {p}^{2}}{2m}+v_{0}-F_0(y-y_0),
\end{align}
with the normalized Gaussian wavefunction, \eqref{eq:Gaussianansatz} centered at $y=y_0$ is given by,
\begin{align}
\label{eq:psi_linearpot}
\chi(y,t) &= \exp{\left[-\Theta_{[A_l,b_l,c_l]}(y-y_c(t))\right]} \\
[A_l,b_l,c_l]=&\left[\frac{G_y(t)}{2},-i k_{yc}(t),\right.
-\frac{1}{4}\log \frac{G_{r0y}}{2\pi}\notag\\
&\left.+\frac{1}{2}\log{\frac{G_{0y}}{G_y(t)}}-i \frac{S_c(t)}{\hbar}\right]
\end{align}
% \begin{align}
% \label{eq:psi_linearpot_free}
% \chi(y,t) &= e^{i\Phi_{g}/\hbar}u(y+F t^2/2m,t)
% \end{align}
% where, $\Phi_g=-[F^2 t^3/(6m)+F y t+t v_{01}-t F y_0]$

where $p_c(t)=\hbar k_{yc}(t)$,
\begin{align}
&y_c(t)=y_0+\frac{p_{0y}}{m}t+\frac{F_0}{2m}t^2,~~ p_{c}(t)=p_{0y}+F_0 t,\notag\\
&S_c(t) =p_{0y} y_0+ \left(\frac{p_{0y}^2}{2m}-v_{0}\right)t
+\frac{ p_{0y} F_0}{m}t^2+\frac{F_0^2}{3m}t^3
\end{align}
% \begin{align}
% \label{eq:psi_linearpot}
% \chi(y,t) &= \exp{\left[-\Theta_{[A_l,b_l,c_l]}(y-y_c(t))\right]} \\
% [A_l,b_l,c_l]&=[\frac{G_y(t)}{2},-ip_{yc}(t)/\hbar ,
% -\frac{1}{4}\log \frac{G_{ry}}{2\pi}\notag\\
% &+\frac{1}{2}\log{\frac{G_{0y}}{G_y(t)}}- \theta(t)-i\frac{\Phi_g}{\hbar}]
% \end{align}
% where,
% \begin{align}
% & y_c(t)=y_0+\frac{p_{0y}}{m}t+\frac{F_0}{2m}t^2, ~~p_{yc}(t)= p_{0y},\notag\\
% &G_y^{-1}(t)=G^{-1}_{0y}+i \frac{\hbar}{2m} t,~~\theta(t)=i\frac{ p_{0y}^2 t}{2m\hbar}, \notag\\
% &\Phi_g(y,t)=p_{0y} y_0- (v_{01} -F_0 (y-y_0)) t-\frac{F_0^2 t^3}{6m} 
% \end{align}

Assuming short Bragg-Pulses and thus negligible changes in $G(t)$, such that, $G_y(t)\approx G_{0y}=1/\sigma^2_y$ gives,
\begin{align}
\label{eq:approx_al_bl_cl}
[A_l,b_l,c_l]&=[\frac{G_{0y}}{2},-i k_{yc}(t),
-\frac{1}{4}\log \frac{G_{r0y}}{2\pi}-i \frac{S_c(t)}{\hbar} ].
\end{align}
With the initial momentum, $\hbar k_{0y}=\hbar k_{0z} = 0$, and $z_{0}=0$, and using Eqs. $\eqref{eq:psi_linearpot}$, $\eqref{eq:approx_al_bl_cl}$, $\eqref{eq:psi_final}$, $\eqref{eq:psi_final_Abc}$ we can find the general solution of separable linearly approximated potential of type $\eqref{eq:quadexpansion_4}$.  

For our particular case, by linearly approximating eigen-potentials, $\eqref{eq:eigenpotential1}$ as  $\eqref{eq:quadexpansion_4}$ we obtain the wave packet evolutions for y and z dependent wave packets as $\alpha_i(y,t)$ and $\beta_i(z,t)$, with $i\in {1,3}$. After some approximation, we obtain the requisite overlap integrals, 
\begin{align}
&\langle \alpha_{1}(t)|\alpha_{3}(t)\rangle
\approx e^{-\Gamma^2 t^2/2+i\Omega(\rho_0) t} \label{eq:chi13},\\
&\langle \alpha_{1}(t)|\hat{y}|\alpha_{3}(t)\rangle \approx y_0(1+i\Omega_s t)e^{-\Gamma^2 t^2/2+i\Omega(\rho_0) t}\label{eq:expecty13},\\
    &\langle \beta_{1}(t)|\beta_{3}(t)\rangle \approx \frac{1}{\sqrt{1+i t\omega_z \sigma^2_z/a^2_z}}
    \label{eq:chi13z}
\end{align}

where  $a_z = \sqrt{\hbar/m\omega_z}$ is the harmonic oscillator length in the z direction. In \eqref{eq:chi13}, \eqref{eq:expecty13} and \eqref{eq:chi13z}, due to short Bragg-pulse we have also ignored the positional changes of COM of wavepackets, this is also known as impact approximation. So, the dominant effect comes from the superposition of momentum separated classical trajectories of the two fragments, $\chi^{(0)}_{1/3}(t)$.  Now using \eqref{eq:exp0}, \eqref{eq:expN01}, \eqref{eq:expY01}, we obtain populations and expectation values in transverse direction as $n^{(0/1)}(t)$, and $Y^{0/1}(t)$ respectively,
\begin{align}
    n^{(0, 1)}(t)&\approx\frac{N}{2}[1\pm e^{-\Gamma^2 t^2/2}\cos{(\Omega_e t)}], \label{eq:supplementary_formula_diffraction12}\\
    Y^{(0, 1)}(t)&\approx y_0\frac{1\pm e^{-\Gamma^2 t^2/2}[\cos{(\Omega_e t)}+\Omega_s t\sin{(\Omega_e t)}]}{1\pm e^{-\Gamma^2 t^2/2}\cos{(\Omega_e t)}}\notag\\
    &\approx y_0\frac{1\pm e^{-\Gamma^2 t^2/2}\cos{(\Omega_e-\Omega_s) t}}{1\pm e^{-\Gamma^2 t^2/2}\cos{(\Omega_e t)}},\label{eq:Y0analytical}
\end{align}
% Similarly for momentum, using the approximate expression, 
% $\langle \alpha_{1}(t),-i\partial_y\alpha_{3}(t)\rangle\approx t F_0/\hbar e^{-\Gamma^2 t^2-i\Omega(\rho_0) t}$ we obtain,
% \begin{align}
%    K_y^{(0/1)}(t)&\approx F_0 t/\hbar
% \end{align}
% where, $\Gamma^2=
% \Omega^2(\rho_0)8\eta^2_y y^2_0/w^2_0$, 
% $\Omega_e=\Omega(\rho_0)(1-2\eta^2_z)$, 
% $\Omega_s=4\eta^2_y \Omega(\rho_0)$, $\sigma_{y,z}$ are the standard deviations of Gaussian wavelets, $\eta_{y,z}=\sigma_{y,z}/w_0 \ll 1$.
Similarly, we find  for the momentum approximately 
\begin{align}
\langle \alpha_{1}(t),(-i\hbar\partial_y)\alpha_{3}(t)\rangle&\approx 
t F_0e^{i\Omega(\rho_0) t
-\Gamma^2 t^2/2},\\
   \hbar K_y^{(0/1)}(t)&\approx
   t F_0,
\end{align}
where, $\hbar \Gamma=|F_0| \sigma_y$, 
$\Omega_e=\Omega(\rho_0)(1-2\eta^2_z)$, 
$\Omega_s=4\eta^2_y \Omega(\rho_0)$, $\sigma_{y,z}$ are the standard deviations of Gaussian wavelets, $\eta_{y,z}=\sigma_{y,z}/w_0 \ll 1$.
\begin{figure}[htbp]
    \centering
        \includegraphics[width=\linewidth]{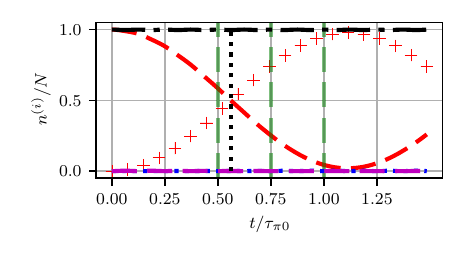}
        \caption{Normalized population vs. 
        normalized time ($t/\tau_{\pi 0}$) for zeroth ($n^{(0)}$, \textcolor{red}{- -}), first ($n^{(1)}$, \textcolor{red}{+ +}), higher-order ($n^{3+}$(\textcolor{blue}{:})), $n^{3-}$(\textcolor{magenta}{- -})) diffraction wavelets, and total population ($n^{(0)}+n^{(1)}$, \textcolor{black}{-.}) in the two lowest diffraction orders. Higher order populations, $n^{3\pm}\approx 10^{-3}$. All the other data used are same as in Fig.~\ref{fig:expectation_value_bragg}. }
    \label{fig:population_supp}
\end{figure}

\begin{figure}[t]
    \centering
        \includegraphics[width=0.9\linewidth]{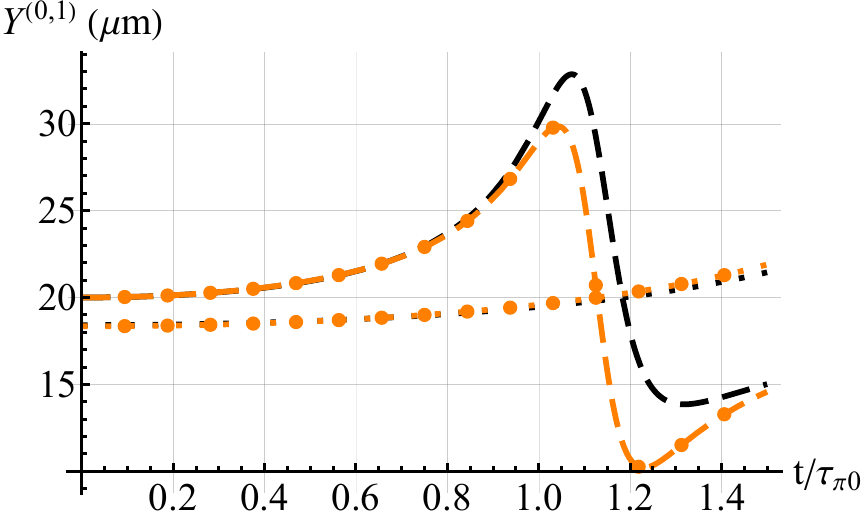}
        \caption{Transverse COM position for the two diffraction orders, $Y^{(0,1)}$ vs. normalized Bragg time 
        $t/\tau_{\pi 0}$.  (\textcolor{black}{\hdashrule[0.3ex]{1.5em}{1.0pt}{2pt}}) $Y^{(0)}$,
        (\textcolor{black}{\hdashrule[0.3ex]{1em}{1.5pt}{0.8pt}})$Y^{(1)}$ corresponds full harmonically approximated optical dipole potential as in \eqref{eq:eigenpotential11}, and $Y^{(0)}$(\textcolor{orange}{$\bullet$}\textcolor{orange}{- -}), $Y^{(1)}$(\textcolor{orange}{$\bullet$}\textcolor{orange}{\hdashrule[0.3ex]{1em}{1.5pt}{0.8pt}}) corresponding to linear Taylor approximation together with impact approximation as in \eqref{eq:formulaBraggcomponents01y}. }
    \label{fig:analytic_mathematica_formula_supp}
\end{figure}
% where, $\Gamma=\sqrt{\sigma^2_y (\Omega^{'}(y_0,0,t))^2/2+\omega^2_z/4}$, $\Omega_e=\Omega(y_0,0,t)+\frac{m\sigma^2_z\omega^2_z}{4\hbar}$, $\Omega^{'}(y_0,0,t)=-4 y_0\Omega(y_0,0,t)/w^2_0$, and $\langle \chi^{(0)}_{1}(z,t)|\chi^{(0)}_{3}(z,t)\rangle \approx 1/\sqrt{1+i\sigma^2_z\omega^2_z t/2+\omega^2_z t^2/2}$, $t_s=y_0/(\sigma^2_y \Omega^{'}(y_0,0,t))$. 
% In order to obtain the Eq. \eqref{eq:supplementary_formula_diffraction1}, \eqref{eq:supplementary_formula_diffraction2}, where we used the approximation, $\ln{1+x}\approx x$ for $|x|<<1$. This is the valid approximation as for short Bragg pulses it follows in our work.
\begin{figure}[t]
    \centering
        \includegraphics[width=0.80\linewidth]{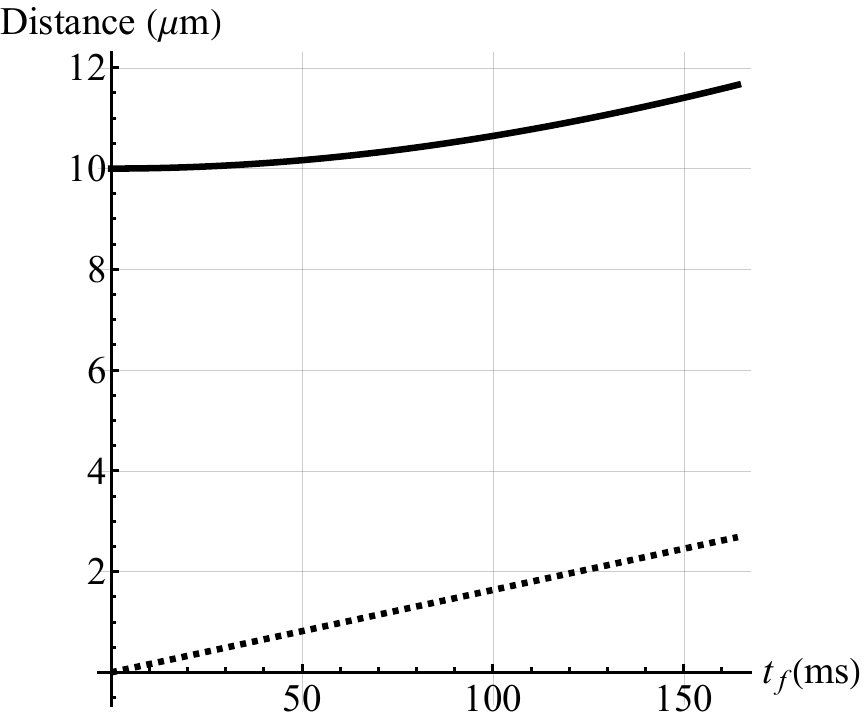}
        \caption{Distance between the 
        COM of the sub-fragments,
        $\Delta Y_{13}(t)=[\langle \chi^{(0)}_{3}(t)\hat{y}|\chi^{(0)}_{3}(t)\rangle-\langle \chi^{(0)}_{1}(t)|\hat{y}|\chi^{(0)}_{1}(t)\rangle]$
        (\textcolor{black}{\hdashrule[0.3ex]{1.5em}{1.0pt}{2pt}}) and total width of the diffraction order wavelet
        $\sigma_{y} (t)=\sigma_y\sqrt{1+t^2/t^2_H}$ 
        (\textcolor{black}{\rule[0.3ex]{1em}{1.0pt}}) calculated at $t=\tau_{\text{b}}+t_{\text{f}}$ vs. free evolution time $t_{\text{f}}$ of the Gaussian wavepackets emerging after the Bragg-pulse $\tau_{\text{b}}=\SI{0.264}{\milli\second}$ and then evolving freely. We have considered the optical dipole potential in the harmonic oscialltor approximation, due to small shift in the transverse direction $(x_0=0 , y_0=20)\SI{}{\micro\meter}$ as compared to beam waist, $w_0=\SI{100}{\micro\meter}$. The figure shows the non-separability of the two fragments even after long duration due to $\sigma_y(\tau_{\text{b}}+t_{\text{f}})\gg\Delta Y_{13}(\tau_{\text{b}}+t_{\text{f}})$. }
    \label{fig:width_centr_supp}
\end{figure}
\newpage
\onecolumngrid
\section{}
\begin{figure}[t]
    \centering
        \includegraphics[width=\linewidth]{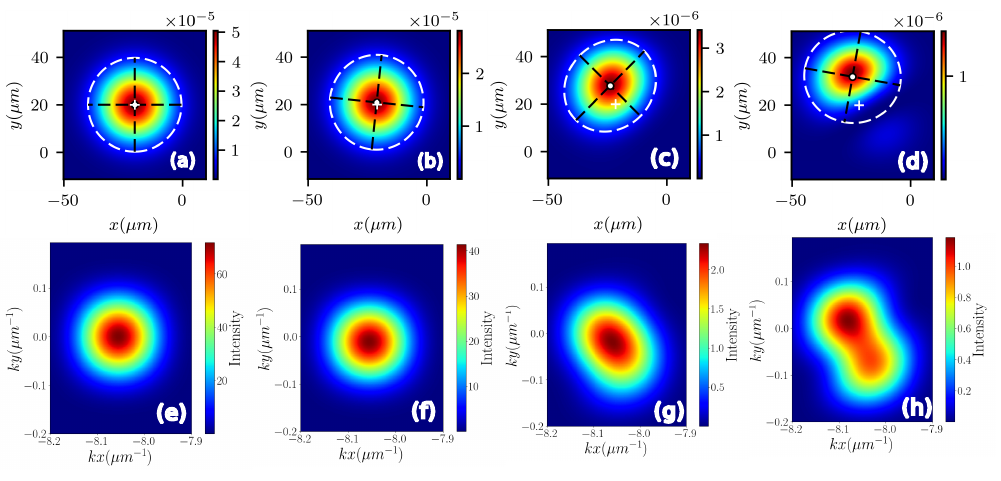}
        \caption{Density of the transmitted diffraction wavelet in real space (a,b,c,d):
        $|\psi^{(0)}(x,y,z=0)|^2$,  and in reciprocal $k$-space (e,f,g,h): $|\Psi^{(0)}(k_x,k_y,k_z=0)|^2$, 
        after a total time of $t=\tau_{\text{b}}+t_{\text{f2}}$,
        $t_{\text{f2}}=\SI{3.4}{\milli\second}$. (a, e) $ \tau_{\text{b}}=0.0 \tau_{\pi 0}$, $n^{(0)}(t)/N = 100 \%$, (b,f) $\tau_{\text{b}}=0.5\tau_{\pi 0}$, $n^{(0)}(t)/N\approx 59.8 \% $, 
        (c, g) $\tau_{\text{b}}=0.99\tau_{\pi 0}$, $n^{(0)}(t)/N\approx 5.3 \% $, and  (d, h) $ \tau_{\text{b}}=1.04\tau_{\pi 0}, n^{(0)}(t)/N\approx 3.0 \% $. Meaning of the symbols is present in the main text.  }
    \label{fig:density_supp}
\end{figure}

\end{document}